\documentclass[journal]{IEEEtran}

\usepackage[dvipsnames]{xcolor}
\usepackage{cite}
\usepackage{array}
\usepackage{amssymb}
\usepackage{amsmath,amssymb,amsfonts}
\usepackage{algorithm}
\usepackage{algpseudocode}
\usepackage{multirow}
\usepackage{etoolbox}
\usepackage{array}
\usepackage{bbm}
\usepackage{subcaption}
\makeatletter
\g@addto@macro\caption@subtypehook{\let\ltx@label\label}
\makeatother
\usepackage{cancel}

\usepackage{makecell}

\usepackage{array}
\newcolumntype{P}[1]{>{\centering\arraybackslash}p{#1}}
\newcolumntype{M}[1]{>{\centering\arraybackslash}m{#1}}

\newcolumntype{C}[1]{>{\centering\let\newline\\\arraybackslash\hspace{0pt}}m{#1}}

\ifCLASSINFOpdf
\usepackage[pdftex]{graphicx}
\else
\fi

\begin{document}

\title{Robust Covert Communications in UAV Swarm-Assisted Heterogeneous IoT Networks\\
\thanks{X. Xia, H. H. Esmat, B. Lorenzo, and D. Goeckel are with the Department
of Electrical and Computer Engineering, University of Massachusetts Amherst, USA (e-mail:xiaohaoxia@umass.edu; habdelhafez@umass.edu;
blorenzo@umass.edu; dgoeckel@engin.umass.edu).}
\thanks{F. Dagefu is with the U.S. Army Combat Capabilities Development Command (DEVCOM) Army Research Laboratory, Adelphi, MD 20783, USA
(e-mail: fikadu.t.dagefu.civ@army.mil).}
 \thanks{Research was sponsored partially by the US National Science Foundation under Grant CNS-2008309 and the Army Research Laboratory and was
accomplished under Cooperative Agreement Number W911NF-23-2-0014.
The views and conclusions contained in this document are those of the
authors and should not be interpreted as representing the official policies,
either expressed or implied, of the Army Research Laboratory or the U.S.
Government. The U.S. Government is authorized to reproduce and distribute
reprints for Government purposes notwithstanding any copyright notation
herein.}
}

\author{\IEEEauthorblockN{Xiaohao Xia, ~\IEEEmembership{Student~Member,~IEEE,} Haitham H. Esmat, ~\IEEEmembership{Member,~IEEE,} Beatriz Lorenzo,~\IEEEmembership{Senior~Member,~IEEE,} Dennis Goeckel,~\IEEEmembership{Fellow,~IEEE,} and Fikadu Dagefu,~\IEEEmembership{Senior~Member,~IEEE} }
}
\maketitle

\begin{abstract}

Heterogeneous Internet of Things (IoT) networks assisted by unmanned aerial vehicles (UAVs) operate across diverse protocols (e.g., WiFi, LoRa, and Zigbee) to collect and offload data from distributed sensors. Ensuring timely and covert communication and coordination in such environments is challenging due to stochastic traffic, UAV mobility, intermittent links, and passive wardens that can fuse cross-protocol observations over time.
This paper develops a robust covert communication framework for UAV-swarm-assisted heterogeneous IoT networks. To the best of our knowledge, this is the first work to study network-level covertness by jointly considering the covertness of both data transmission and control signaling. We propose a multi-protocol UAV architecture that enables cross-technology data collection, local processing, and covert offloading under protocol heterogeneity and uncertain warden locations. We further introduce a global warden abstraction to capture cooperative detection and long-term inference across protocol-specific wardens. Based on this model, we define a new Age of Robust Covert Information (AoRCI) and formulate a joint stochastic optimization problem to optimize scheduling, power control, cross-technology offloading, backup selection, and controller reconfiguration.
To solve this problem, we develop cluster-MAAC-attention, a cluster-based multi-agent actor–critic framework with attention-driven coordination and federated learning. We further incorporate backup connectivity and a lightweight token-based mechanism to preserve covert coordination under controller failures. Simulation results demonstrate substantial gains over baselines, including up to 20× lower system penalty, reduced AoRCI, and improved covert probability and robust connectivity under failures and collaborative multi-warden monitoring.

\end{abstract}


\section{Introduction}

Covert communication \cite{6584948,8883125} aims to hide the existence of a wireless transmission from a passive warden, and has become increasingly important in mission-critical wireless systems where protecting the message content alone is insufficient. This requirement is particularly relevant in UAV-enabled networks, where aerial mobility, dynamic topology, and open wireless propagation increase the exposure of wireless transmissions to passive wardens while also enabling adaptive covert operation. In UAV-assisted IoT systems, this challenge is further amplified because UAVs collect, relay, and offload sensitive data over wireless links and broadcast coordination signaling, rendering both data transmission and control signaling vulnerable to passive monitoring.

Recent works on covert communications for UAV-enabled networks have mainly focused on optimizing UAV trajectory, transmit power, jamming, and beamforming to improve covert performance. Yang \emph{et al.} \cite{10418490} consider multiple active ground wardens with collusive detection and location uncertainty by jointly optimizing 3D trajectory and transmit power. Wang \emph{et al.} \cite{10510254} optimize UAV hovering position and transmit power to improve covert IoT transmission. Li \emph{et al.} \cite{10233463} and Du \emph{et al.} \cite{9849051} investigate jammer-aided UAV-swarm and multi-antenna UAVs, respectively, and show that joint scheduling and power optimization can improve covert rate. More recently, \cite{11302897} considers a stronger adversarial model in which multiple eavesdroppers cooperate in both detection and eavesdropping, and jointly optimizes UAV trajectory and transmit power under channel uncertainty. Although these works provide valuable insights into UAV-assisted covert transmission, they primarily focus on a single-protocol, air-to-ground links, and per-link physical-layer covertness.

The problem becomes more challenging in heterogeneous IoT environments, where UAVs collect data from devices operating over different wireless technologies and subsequently offload the processed data to infrastructure nodes. In such settings, covertness must be balanced against data freshness and communication cost. Zhang \emph{et al.}~\cite{10679827} characterize the tradeoff between information freshness and detection risk in UAV-enabled covert communication through transmit-power optimization. Yang \emph{et al.}~\cite{10.1007/s10207-024-00960-7} study multi-user covert communication in power IoT networks and develop user-selection criteria to improve legitimate transmission quality while reducing detectability at the warden. Li \emph{et al.}~\cite{10848393} incorporate age of information (AoI) awareness into covert communication for industrial IoT networks by jointly optimizing packet generation, power allocation, and scheduling, although their framework is limited to single-protocol settings. As IoT systems become more heterogeneous, multi-protocol and multi-band transmissions create new opportunities for covert operation. Along this direction, Kong \emph{et al.}~\cite{9771821} optimize power, bandwidth, and transmission modality in a dual-band network to maximize the warden’s detection error probability under quality-of-service constraints. Nevertheless, the AoI--covertness tradeoff in heterogeneous UAV-assisted IoT networks remains largely unexplored, particularly under dynamic conditions where mobility, link availability, and protocol diversity jointly affect covert operation. Our preliminary work \cite{10757651} demonstrated that multi-protocol UAVs can exploit cross-technology offloading to reduce the tradeoff between information freshness and energy cost in heterogeneous IoT systems. However, prior studies do not address whether a heterogeneous UAV swarm can sustain covert operation over time when UAV mobility, link outages, and controller failures affect covert data collection and offloading.

Moreover, in UAV swarms, covert operation depends not only on the detectability of individual transmissions, but also on the sustained availability of both covert data offloading and covert control signaling. Even when each transmission satisfies a physical (PHY) covert constraint, covert operation at the swarm level may still fail due to link unavailability, exposure of control signaling, or the accumulation of passive observations that enable adversaries to infer future transmission opportunities and coordination patterns. This challenge is especially important because UAV coordination relies on control signaling, including association decisions, protocol and channel selection, scheduling, power control, and controller handover, all of which may reveal side information that improves future detection. Existing robust covert communication works mainly address robustness from a PHY-layer perspective. 
For example, \cite{9419777} studies covert transmission under imperfect channel distribution information and derives robust power-allocation strategies under several uncertainty models. 
In \cite{10633254}, the authors investigate robust covert multicasting with STAR-RIS under hardware impairment and imperfect wiretap \textcolor{black}{channel state information} (CSI).
The work in \cite{11165363} studies energy-efficient beamforming for covert integrated sensing and communication (ISAC) under imperfect CSI and multiple wardens. 
Although these studies provide important insights, they treat robustness primarily as a PHY-layer issue tied to CSI uncertainty, beamforming, or trajectory/power adaptation. 

Related works have addressed control-signal security under jamming attacks \cite{11036661}, AoI-aware covert transmission of state updates in cyber-physical systems \cite{11030569}, and secure transmission of UAV control information under secrecy constraints \cite{10464362}. Nevertheless, they do not study covert control signaling, i.e., hiding the existence of the control transmission itself, nor its joint interaction with covert data offloading in heterogeneous UAV-enabled IoT networks. To the best of our knowledge, this paper is the first to investigate robust covertness from a network layer perspective in which both data transmission and control signaling must remain covert over time in the presence of passive wardens.

Motivated by these gaps, this paper investigates robust covert communication in a UAV-swarm-assisted heterogeneous IoT network in which multi-interface UAVs collect data from heterogeneous IoT devices, locally process the collected packets, and covertly offload them to infrastructure nodes. We develop a network layer 
notion of robust covertness that jointly captures covert data delivery, covert control signaling, covert link availability under dynamic conditions, and degradation caused by long-term passive inference. Then, we define the Age of Robust Covert Information (AoRCI) and formulate a joint optimization problem for scheduling, offloading, backup selection, and power adaptation. Since the resulting problem is stochastic and sequential, we further develop a learning-based solution to support robust covert operation in dynamic heterogeneous UAV swarms. 

The main contributions of this paper are summarized as follows:
\begin{itemize}
    \item We develop a UAV swarm-assisted heterogeneous IoT architecture in which multi-interface UAVs collect data from devices operating over different wireless protocols, locally preprocess the collected packets, and exploit cross-technology offloading for covert delivery to infrastructure nodes. The proposed architecture captures protocol diversity, UAV mobility, and multiple protocol-specific passive wardens, while enabling cross-protocol UAV collaboration under uncertainty due to (i) unknown location of Willies, (ii) data generation across diverse protocols, and (iii) UAV mobility.

    \item A network-level notion of robust covertness is introduced that jointly captures covert data link availability, covert control link availability, and long-term passive inference. To model a stronger adversary, we propose a global Willie abstraction that captures the collaborative detection and inference capability of multiple protocol-specific wardens. We further enhance covert connectivity through seven backup strategies and a token-based role-switching mechanism that preserves covert coordination under controller failures.

    \item We define the AoRCI and formulate a joint optimization problem to minimize AoRCI and communication cost. Central to this formulation is a robust covert service model in which successful packet delivery depends jointly on covert data link availability, covert control availability, payload confidentiality, and control-plane inference risk. Based on this model, we optimize data scheduling, local execution, cross-technology offloading, backup selection, and transmit-power allocation.

    \item \textcolor{black}{
     We propose a cluster-based multi-agent actor--critic framework with attention and federated learning, referred to as cluster-MAAC-attention, to solve the resulting stochastic sequential decision problem. In this framework, sub-UAVs optimize collection, execution, and offloading decisions, while center UAVs coordinate power allocation across the swarm. We further incorporate a token-based reconfiguration mechanism to preserve coordination after center-UAV failures. Extensive simulations demonstrate significant improvements in AoRCI, covert offloading performance, and robustness relative to benchmark schemes.
    }
\end{itemize}

\begin{figure*} [h]
\includegraphics[width=0.7\linewidth]{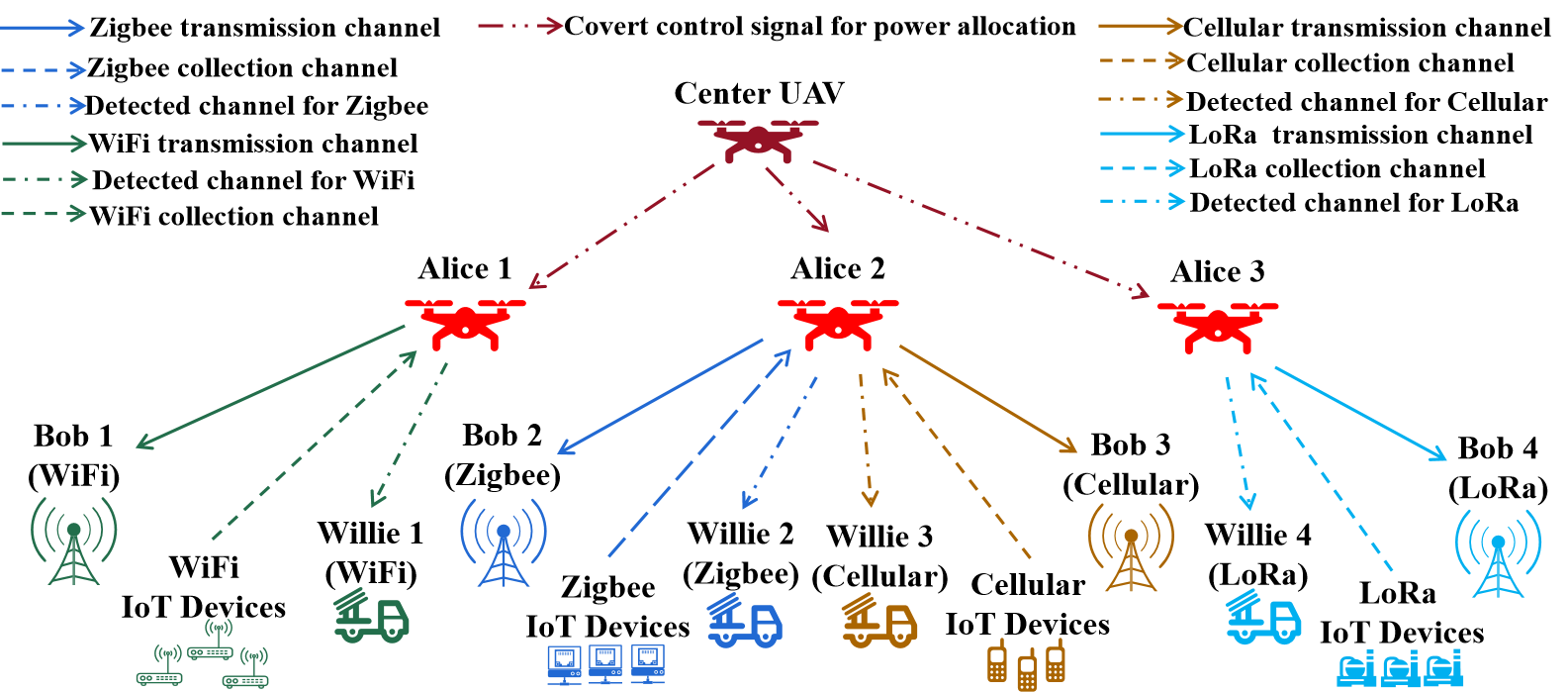}
\centering 
\caption{UAV-enabled Heterogeneous IoT Network Architecture.}
\vspace{-1em}
\label{System model}
\end{figure*}

\textcolor{black}{The remainder of this paper is organized as follows. Section II presents the system model and covert link availability. Section III develops the network-level robust-covertness model. Section IV formulates the optimization problem. Section V describes the collaborative learning framework and reconfiguration (token) mechanism. Section VI presents the numerical results. Section VII concludes the paper.}

\section{\textcolor{black}{System Model}}
\subsection{UAV Swarm-Assisted Heterogeneous IoT Architecture}
We consider a heterogeneous IoT network architecture, as shown in Fig.~\ref{System model}, that consists of a UAV swarm coordinated by a center UAV. Each UAV in the swarm collects data from heterogeneous IoT devices, performs local preprocessing on the collected data, and subsequently offloads it to the corresponding access point (AP).
Specifically, a set of $I$ UAVs (Alices), denoted by $\mathcal{I} = \{1, ..., i, ..., I\}$, is deployed within the swarm to collect data from a set of $K$ IoT devices, $\mathcal{K} = \bigcup_z \mathcal{K}_z = \{1, ..., k, ..., K\}$, 
\textcolor{black}{where each device operates on a wireless protocol, or equivalently a radio access technology (RAT),
$z \in \mathcal{Z}=\{1,\ldots,z,\ldots,Z\}$.}
\textcolor{black}{In this paper, we use protocol and RAT interchangeably to denote communication technology.}
Here, $\mathcal{K}_z$ denotes the subset of IoT devices using protocol $z$, thereby capturing the heterogeneous nature of the considered IoT environment. Each Alice $i \in \mathcal{I}$ can operate on up to $Z_i \leq Z$ interfaces and has computing and caching capabilities. These capabilities enable each UAV to support multi-protocol communications, temporarily store the collected data, and preprocess it locally before transmission. After local processing, each Alice delivers the processed data to an AP (Bob) $j \in \mathcal{J}$, operating on a particular protocol $z$, where $\mathcal{J} = \bigcup_z \mathcal{J}_z$ is the set of all Bobs and $\mathcal{J}_z$ represents the Bobs operating on protocol $z$. 

The network also includes a set of $X$ wardens (Willies), denoted by $\mathcal{X} = \bigcup_z \mathcal{X}_z = \{1, ..., x, ..., X\}$, where each warden $x \in \mathcal{X}$ monitors a specific protocol and spectrum band and may detect communications between Alice and Bob. Therefore, the offloading decisions must be designed to ensure that the UAV transmissions remain covert. Consequently, Alice must optimize data scheduling for collection, local preprocessing, and offloading, as well as interface selection and transmission power, to minimize the risk of detection. Leveraging multiple interfaces, Alice may collect data on one interface and offload it on another, exploiting \textcolor{black}{cross-technology (CT)} offloading. 
This allows UAVs to decouple the data collection protocol from the data offloading protocol, thereby improving communication flexibility and enhancing covertness against Willie’s monitoring. Additionally, the center UAV $v$ acts as the swarm coordinator and assists Alices in adjusting their transmission power during data offloading. In particular, it facilitates coordination among UAVs, enabling their offloading strategies to adapt to network conditions and the presence of wardens.

\subsection{Data Scheduling, Computing, and Cross-Technology Offloading}
\textcolor{black}{Each IoT device $k$ independently generates data of a packet size $d^{z}_{k}$ and a time duration $\psi^{z}_{k}$. For each device $k$, the data generation is characterized by a rate $\lambda_k$ and a probability of arrival $b^k_g$. These generated data packets are then locally stored in each device, awaiting collection by Alice.}

Each Alice $i$ can collect data from an IoT device $k$ in its transmission range per interface $z$ at a time
\begin{equation}
\label{collection_ki} 
\sum\nolimits_{k=1}^K c_{ik}^z(t) \leq 1
\end{equation} 
where $c_{ik}^z(t) \in \{0,1\}$ is the binary indicator for data collection. The collected data is stored in the corresponding collection buffer $\mathcal{B}_{col,i}^z$ of interface $z$, and it will be
scheduled for local processing as 

\begin{equation}
\label{MMG_Exe}
\sum\nolimits^{B^z_{col,i}}_{q=1} {e}^{z,q}_{ik}(t) \leq 1
\end{equation}
where ${e}^{z,q}_{ik}(t) \in \{0,1\}$ is the indicator of packet selection $q$ for execution. The computation time for executing a packet of size $d^{z}_{k}$ in Alice $i$ with CPU frequency $\sigma_i$ is
$\tau_{ik}^z (t)= d^{z}_{k}/\sigma_i$.

Afterward, the packet is stored in the execution buffer $\mathcal{B}_{exe,i}^z$ until Alice $i$ offloads it to a nearby Bob $j$ using protocol $z$ or $z'$, 
\textcolor{black}{where the latter case is enabled through CT offloading, i.e., a packet is collected on one protocol and offloaded on another.}
The offloading decision must satisfy

\begin{equation}
\label{off_de}
\sum\nolimits_{j=1}^J o^z_{ij,k}(t) + o^{zz'}_{ij,k}(t)  \leq 1
\end{equation}
where $o^z_{ij,k}(t), o^{zz'}_{ij,k}(t) \in \{0,1\}$  are the indicators for offloading to Bob $j$ operating in protocol $z$ ($j =j_z \in \mathcal{J}_z$) or $z'$ ($j =j_{z'} \in \mathcal{J}_{z'}$), respectively. $\mathcal{J}_z$ and $\mathcal{J}_{z'}$ are the sets of Bobs using protocol $z$ and $z'$, respectively. 

At time $t$, each Alice $i$ can collect, execute, or offload data on interface $z$,
\begin{equation}
    \label{M_MG_decision}
    c_{ik}^z(t)+{e}^{z,q}_{ik}(t)+o^z_{ij,k}(t) + o^{zz'}_{ij,k}(t)\leq 1
\end{equation}

\subsection{Communication Model}

\textcolor{black}{We consider a time-slotted system in which}
transmissions between IoT device $k$ and Alice $i$, and Alice $i$ and Bob $j$ can be modeled as an air-to-ground (A2G) channel with line-of-sight (LoS) and non-line-of-sight (NLoS) path loss components  \cite{9426913}. 
The link capacity $R_{ki}^z$ from IoT device $k$ to Alice $i$, and 
the link capacity $R_{ij}^z$ from Alice $i$ to Bob $j$ at time $t$ is,  

\begin{equation}
\label{rateeee}
\begin{array}{c}\textcolor{black}{
R_{ki}^z(t)= W_1^{z}log_2(1+\frac{P_k(t)g^{z}_{ki}}{N_iW^z_1})}\\
\\
\textcolor{black}{R_{ij}^z(t)= W_2^{z}log_2(1+\frac{P_i(t)g^{z}_{ij}}{N_jW^z_2+\sum\limits_{z' \in\mathcal{Z}^I, z'\neq z } \sum\limits_{i'}\chi^{z'}_{i'j}})}\\
\\
\end{array}
\end{equation}
where $W_1^{z}$ and $W_2^{z}$ are the bandwidths for data collection and offloading in interface $z$, respectively. $P_k(t)$ and $P_i(t)$ are the transmission power of the IoT device $k$ and Alice $i$ at time $t$, respectively. Alice $i$ adjusts the power to avoid being detected by Willie as $P_i(t) =p_i(t) P_{i, max}$, where $p_i(t)$ is a fraction of the maximum power $P_{i,max}$. $N_i$ and $N_j$ are the noise power spectral densities at Alice $i$ and Bob $j$, respectively.
$g^z_{k,i}$ is the channel gain between the IoT device $k$ and Alice $i$, and $g^z_{i,j}$ between Alice $i$ and Bob $j$ on interface $z$.
$\chi^{z'}_{i'j}= P_{i'} g^{z'}_{i'j}$ denote the interference power caused by any Alice $i' \in  \mathcal{I}_j$, where $\mathcal{I}_j$ is the set of Alices in the interference range of Bob $j$ \textcolor{black}{transmitting in $z' \in \mathcal{Z}^{I}$, $\forall z'\neq z$, and $\mathcal{Z}^{I}$ is the set of protocols operating in overlapping
bands.} $g^{z'}_{i'j}$ is the channel gain between $i'$ and $j$. The A2G channel model is described in \cite{9426913}. 

Alice moves following a random mobility model \cite{app13042131} to collect and offload data with the position at time slot $t$ obtained as follows:
\begin{equation}
    \begin{array}{c}
    \label{move}
     move_i(t) = move_i(t-1) +  \begin{bmatrix} r^i_{move}(t-1) \cdot \cos(\Gamma) \\ r^i_{move}(t-1) \cdot \sin(\Gamma) \end{bmatrix}
     \end{array}
\end{equation}
where $ r^i_{move}$ is the mobility radius, and $\Gamma$ is the angle offset in the moving direction. $\Gamma$ is a randomly generated value to determine the UAV movement direction. At the same time, the movement $move_i(t)$ in time slot $t$ is constrained by the mobility radius $ r^i_{move}$ as follows:
\begin{equation}
    \|move_i(t)\|_2 \leq r^i_{move}
    \label{Moveeeee}
\end{equation}

As is common in the study of covert communications, we assume that Alice has \emph{uncertainty} regarding the warden Willie, including Willie's location, received power, noise level, and eavesdropping capability \cite{6584948}. Willie is assumed to be a \emph{passive adversary} who does not transmit or interfere with the network, but attempts to detect or decode Alice’s transmissions based solely on received signals.

When Alice $i$ offloads data to Bob $j$, warden Willie $x$ attempts to detect the transmission by performing a binary hypothesis test. Hypothesis $H_0$ corresponds to the case where Alice is not transmitting, while hypothesis $H_1$ corresponds to the case where Alice is transmitting. Given the received power $P_{rcv,x}$ at Willie $x$, noise spectral density $N_x$, and bandwidth $W_2^z$, Willie’s observations follow the conditional Gaussian distributions
\begin{eqnarray}
H_0 &: & \mathcal{N}(0, N_x W_2^z), \nonumber \\
H_1 &: & \mathcal{N}(0, N_x W_2^z + P_{rcv,x}),
\label{hypotheses}
\end{eqnarray}
which correspond to a standard energy-detection model.

The performance of Willie’s hypothesis test is characterized by two probabilities: (i) the probability of false alarm $P_{FA}$, defined as deciding $H_1$ when $H_0$ is true; and (ii) the probability of missed detection $P_{MD}$, defined as deciding $H_0$ when $H_1$ is true. Conditioned on a given received power $P_{rcv,x}$ (which is unknown to Alice), Willie’s probability of error is given by $P_e(P_{rcv,x})
={P_{FA}(P_{rcv,x}) + P_{MD}(P_{rcv,x})}/{2}$,
as commonly adopted in covert communication analysis \cite{10757651}.

Alice’s transmission is deemed covert at level $\epsilon$ if Willie’s average probability of error satisfies $P_e = \mathbb{E}\!\left[P_e(P_{rcv,x})\right] \geq \frac{1}{2}-\epsilon$,
where the expectation is taken over fast fading and other transient environmental effects. Since Alice does not have perfect knowledge of $P_{rcv,x}$, she instead enforces a probabilistic covertness constraint by ensuring a sufficiently small covert outage probability. Specifically, the system is covert at level $\epsilon$ with probability at least $1-\delta$ if $\Pr\!\left(
P_e(P_{rcv,x}) \leq \frac{1}{2}-\epsilon\right)< \delta$.

The probability of error of Willie’s hypothesis test can be upper-bounded using the Kullback--Leibler (K--L) divergence between the distributions observed under $H_0$ and $H_1$. In particular, showing that 
$\mathcal{D}(P_0,P_1) < 2\epsilon^2$ is sufficient to guarantee $\epsilon$-level covertness \cite{6584948}. For the Gaussian model in (\ref{hypotheses}), assuming $\hat{o}$ independent observations and that $P_{rcv,x}$ is known to Willie, the K--L divergence is given by \cite{6584948}
\begin{eqnarray}
\mathcal{D}(P_0,P_1)
&=&
\frac{\hat{o}}{2}
\Bigg[
\ln\!\left(1+\frac{P_{rcv,x}}{N_x W_2^z}\right)
\nonumber \\
&&\quad
-
\left(1+\left(\frac{P_{rcv,x}}{N_x W_2^z}\right)^{-1}\right)^{-1}
\Bigg].
\label{kl_distance}
\end{eqnarray}

The right-hand side of (\ref{kl_distance}) is monotonic in the received signal-to-noise ratio $\frac{P_{rcv,x}}{N_x W_2^z}$. Consequently, the condition $\mathcal{D}(P_0,P_1) < 2\epsilon^2$ is equivalent to enforcing $\frac{P_{rcv,x}}{N_x W_2^z} < \tau_\epsilon$, for a threshold $\tau_\epsilon$ that depends on $\epsilon$ and $\hat{o}$. Under Alice’s uncertainty about mobility and propagation conditions, this constraint induces a threshold $P_{th,x}$ on the received power at Willie such that $\epsilon$-level covertness is achieved with probability at least $1-\delta$.

Accordingly, Alice dynamically adjusts her transmit power using an adaptive policy $p_i(t)\in[0,1]$, where the instantaneous transmit power is $p_i(t)P_{i,\max}$. The received power at Willie $x$ in time slot $t$ is $P_{rcv,x}(t)=\frac{p_i(t)P_{i,\max}}{\overline{L}_{ix}(t)}$,
where $\overline{L}_{ix}(t)$ denotes the average air-to-ground path loss between Alice $i$ and Willie $x$ based on the A2G model in \cite{9426913}. The covertness constraint 
\begin{equation}
P_{rcv,x}(t) < P_{th,x}   
\label{eq:covert_const}
\end{equation}
will be enforced in the optimization problem in Section~IV.

The PHY-layer covertness model developed in this subsection characterizes Willie’s detection capability per communication link under uncertainty and determines the received-power threshold required to satisfy $\epsilon$-covertness. Building on this link-level PHY model, the following section introduces a network-level notion of robust covertness that further accounts for link availability, multiple passive Willies, data-plane eavesdropping, and control-plane inference under dynamic network conditions.

\begin{figure*} [h]
\includegraphics[width=0.7\linewidth]{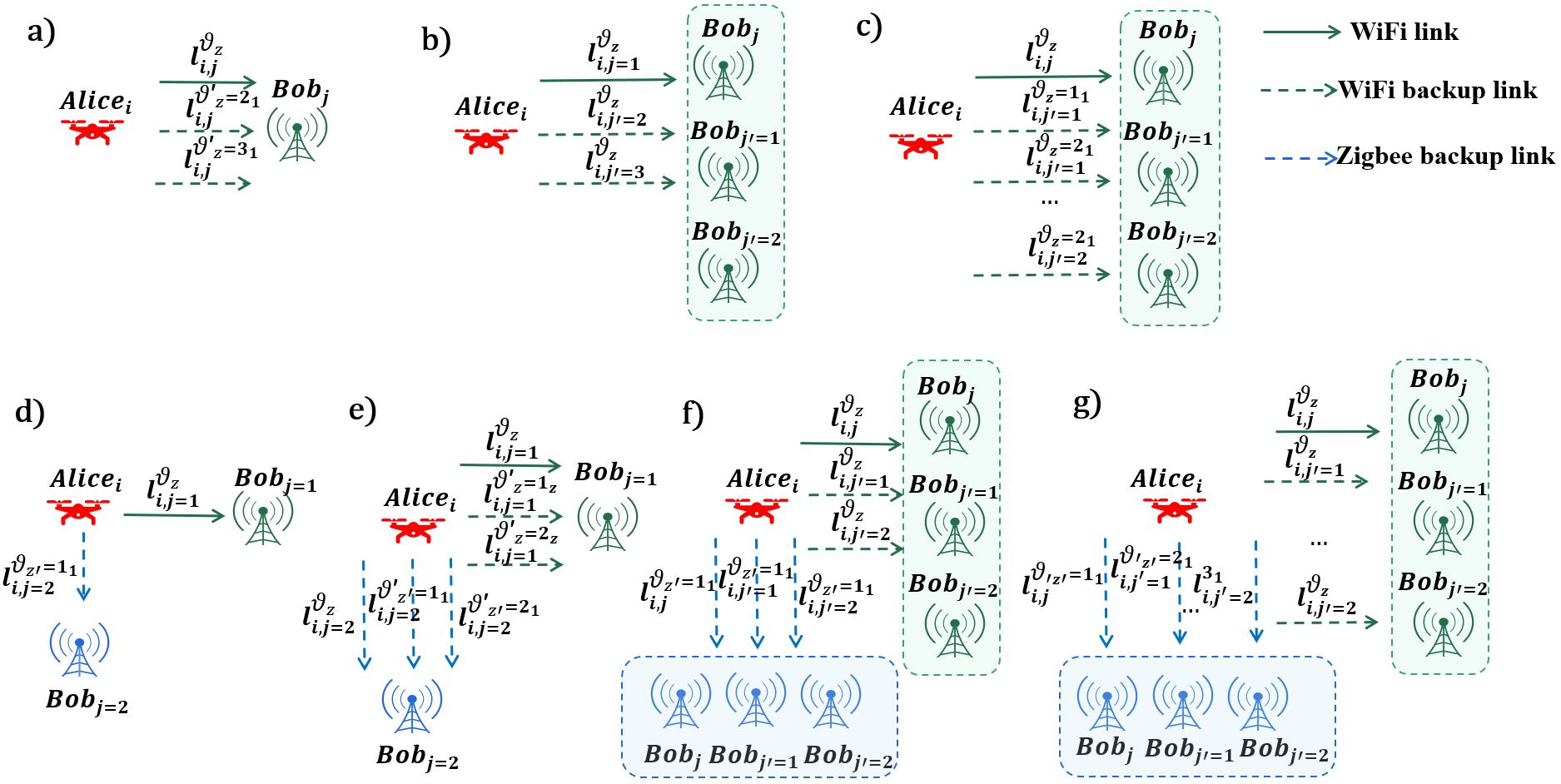}
\centering 
\caption{\textcolor{black}{Illustration of backup schemes and link availability probability $l_{ij}^{\vartheta_z}$
: a) backup channel $\vartheta'_z$ in protocol $z$, b) backup Bob $j'$ for Alice $i$ in channel $\vartheta_z$, c) backup channel $\vartheta'_z$ and Bob $j'$ for Alice $i$'s transmission on protocol $z$, d) backup protocol $z'$ on channel $\vartheta_z$ for Alice $i$'s transmission to Bob $j$, e) backup protocol $z'$ and channel $\vartheta'_{z'}$, f) backup protocol $z'$ and Bob $j'$, and g) backup protocol $z'$, channel $\vartheta'_{z'}$ and Bob $j'$. 
}
}

\label{model} 
\end{figure*}

\subsection{Covert Link Availability}
\textcolor{black}{We consider that Alice $i$ can communicate with Bob $j$ on any available frequency channel $\vartheta_z \in \Theta_z=\{1,...,H_z\}$, and Bob $j$ is responsible for processing the received data. 
We define $\beta^{{\vartheta}_z}_{ij}$ as the probability that channel $\vartheta_z \in \Theta_z$ is available between Alice $i$ and Bob $j$ in protocol $ z$. 
} 
The connection may be interrupted due to Alice $i$ moving from the coverage area of Bob $j$ (or equivalently if the received power at Bob is less than a threshold) with probability  $P^{\vartheta_{z}}_{out,ij}$ or due to being detected by Willie $x$ with probability $P^{\vartheta_{z}}_{cout,ix}$. Recall that each Willie operates on a specific protocol $z$ and monitors transmissions over the corresponding frequency channels.
Thus, the probability of channel availability $\beta^{\vartheta_{z}}_{ij}(t)$ is  %

\textcolor{black}{
\begin{equation}
        \beta^{\vartheta_{z}}_{ij}(t) = (1-P^{\vartheta_{z}}_{out,ij}(t))\cdot(1- P^{\vartheta_{z}}_{cout,ix}(t)),
    \label{interruption}
\end{equation}
}
where the probability that the link between Alice $i$ and Bob $j$ on the channel $\vartheta_z$ is detected by Willie $x$ is 
\begin{equation}
 P^{\vartheta_{z}}_{cout,ix}(t) = Pr (\frac{p_i(t)P_{i,max}}{\overline{L}_{ix}(t)}\geq P_{th,x})  
    \label{outage_eq}
\end{equation}

The probability of link interruption $P^{\vartheta_{z}}_{out,ij}(t)$ is obtained as
\textcolor{black}{
\begin{equation}\small
     \begin{split}
    P^{\vartheta_{z}}_{out,ij}(t) = 1- \frac{1}{2} \left[ 1 + \text{erf} \left( \frac{10 \log \left( \frac{d^z_{ij}}{tr_i(t)} \right)}{\sqrt{2 } \log(10)\Psi} \right) \right]
    \end{split}
    \label{eq: p-link}
\end{equation}}
\textcolor{black}{which depends on the distance $d^z_{ij}$ between Alice $i$ and Bob $j$ on protocol $z$ at time $t$, the transmit power $P_i(t)$ of Alice $i$ on protocol $z$, the transmission range $tr_i(t)$ of Alice $i$, and the ratio of the standard deviation of shadowing to path loss exponent $\Psi$ \cite{6798443}.} \textcolor{black}{The transmission range $tr_i(t)$ as a function of the received power at Bob $j$ can be derived from \cite{9426913} using the A2G channel model}. 

\textcolor{black}{We assume that Bob can receive up to $N_j$ transmissions simultaneously on different channels, and we denote the probability of availability for Bob $j$ on channel $\vartheta_z$ by $n_{j}$. } 

\textcolor{black}{The probability that the link between Alice $i$ and Bob $j$ using protocol $z$ is available for covert communication on channel $\vartheta_z$ is:}
\textcolor{black}{
\begin{equation}
     l^{\vartheta_{z}}_{ij}(t)= \beta^{\vartheta_{z}}_{ij}(t)\cdot n_j(t),
     \label{eq: available-channel-p}
\end{equation}}
where $\beta^{{\vartheta}_z}_{ij}$ is the probability that channel $\vartheta_z$ is available between Alice $i$ and Bob $j$, and $n_j$ is the probability that Bob $j$ is available on $\vartheta_z$.

 Similarly, a covert control link from center UAV (UAV controller) $v$ to Alice $i$ on control channel $\hat{\vartheta}_z$ is available with probability $l^{\hat{\vartheta}_{z}}_{vi}(t)$ if the transmission is not interrupted by mobility or controller failure and it is not detected by any warden monitoring protocol $z$,

\begin{equation}
     l^{\hat{\vartheta}_{z}}_{vi}(t)= \beta^{\hat{\vartheta}_{z}}_{vi}(t) = (1-P^{\hat{\vartheta}_{z}}_{out,vi}(t))\cdot(1- {P}^{\hat{\vartheta}_{z}}_{cout,vx}(t)),
     \label{eq: available-channel-s}
\end{equation}
where ${P}^{\hat{\vartheta}_{z}}_{cout,vx}(t)$ and $P^{\hat{\vartheta}_{z}}_{out,vi}(t)$ are obtained as in (\ref{outage_eq}) and (\ref{eq: p-link}), respectively.

Moreover, control signaling may reveal coordination patterns related to cross-technology offloading, such as protocol selection, channel switching, backup strategies, and Alice--Bob association. These patterns are particularly evident when multiple protocol-specific Willies collaborate and share their observations over time to infer future transmission opportunities and communication strategies. 
Accordingly, in the next section, we introduce a stronger adversarial model to capture the aggregate inference capability arising from the joint monitoring and collaboration of multiple passive Willies and new strategies to improve covertness.

\section{Robust Covertness}
\label{sec:robust_covertness}

Even when the PHY covert constraint in Section II-C is satisfied for each individual transmission, covert operation at the swarm level may still be compromised by link interruptions, control signal exposure, and long-term passive inference. In particular, robust covert communication in heterogeneous UAV-assisted IoT networks depends not only on per-link detectability but also on whether the network can sustain covert data transmission and covert control coordination under mobility, channel variability, failures, and multiple wardens. This motivates a network-level notion of \emph{robust covertness}, which explicitly accounts for multiple passive Willies, control signal inference, backup resources, and swarm reconfiguration.

\subsection{Global Passive Willie}

We introduce a \emph{global Willie}, which is an abstraction of colluding protocol-specific Willies that share observations over time. 
 This stronger adversary remains passive, i.e., it does not jam, inject, or modify packets, but it correlates data-plane and control-plane observations to infer hidden network decisions.

For a transmission on channel $\chi_z$ of protocol $z$, where $\chi_z$ denotes either a data channel $\vartheta_z$ or a control channel $\hat{\vartheta}_z$, the detection probability under the global Willie abstraction is
\begin{equation}
\bar{P}_{cout}^{\chi_z}(t)
=
1-\prod_{x\in \mathcal{X}_z}\left(1-P_{{cout},x}^{\chi_z}(t)\right),
\label{eq:fusion_detection}
\end{equation}
where $P_{{cout},x}^{\chi_z}(t)$ denotes the covert detection probability of Willie $x\in \mathcal{X}_z$ on protocol $z$. Recall that each Willie monitors one protocol and its corresponding spectrum band. Equation \eqref{eq:fusion_detection} captures the fact that a transmission is detected once any Willie observing the same RAT succeeds.

\textcolor{black}{
Accordingly, in the remainder of the paper, the data link and control link availability expressions in Section II-D will use the cooperative detection probability $\bar{P}_{cout}^{\chi_z}(t)$ in \eqref{eq:fusion_detection} when global Willie cooperation is considered.
}

Moreover, the global Willie can exploit repeated control-plane observations to infer coordination patterns across RATs. In the considered system, the control signaling includes information about the selected backup strategy, Alice--Bob association, protocol and channel selection, transmission scheduling, power control, and a token flag indicating whether the current center UAV has failed and a designated UAV must take over the controller role. Since protocol-specific wardens can share observations over time, these control signals may reveal information about future transmission opportunities and cross-technology offloading patterns. Thus, the resulting global Willie is inherently a CT global Willie. For brevity, we hereafter refer to it simply as the global Willie.

Since the center UAV may fail or become unavailable, the swarm requires a reconfiguration mechanism to preserve covert coordination. To this end, a token-based role-switching mechanism is employed, whereby a designated backup UAV can assume the controller role when the current center UAV fails. This mechanism is described in more detail in Section V. While this mechanism maintains control plane continuity, it also changes the temporal observations by the global Willie. Therefore, both control plane exposure and controller switching must be reflected in the long-term inference model.

Let $\bar{P}_{cout,v_c(t)i}^{\hat{\vartheta}_z}(t)$ denote the cooperative detection probability of the control transmission from the active center UAV $v_c(t)$ to Alice $i$ at slot $t$ under the global Willie. This is obtained by the cooperative detection model in (\ref{eq:fusion_detection}) and represents the control plane exposure observed by the adversary per time slot. Then, the accumulation of control plane inference over an observation window of length $T$ is modeled as
\begin{equation}
P_{\mathrm{CTL}}(T)
=
1-\exp\!\left(-\lambda_{\mathrm{CTL}}T\right),
\label{eq:pctl}
\end{equation}
where $\lambda_{\mathrm{CTL}}\geq 0$ is the effective control-plane inference rate.

Let $v_c(t)$ denote the UAV acting as the center UAV at slot $t$, and let $\mathcal{I}_v$ denote the set of sub-UAVs (Alices) coordinated by the center UAV of swarm $v$. We define
\begingroup
\makeatletter
\patchcmd{\math@cr@@@gather}{\global\lineht@\z@}{}{}{}
\makeatother
\begin{equation}
\begin{split}
\lambda_{\mathrm{CTL}}
=&
\lambda_{\mathrm{CTL}}^{\max}
\frac{1}{(T_{\mathrm{obs}}-1)|\mathcal{I}_v|}
\sum_{t=2}^{T_{\mathrm{obs}}}\sum_{i\in \mathcal{I}_v}\sum_z
\bar{P}_{cout,v_c(t)i}^{\hat{\vartheta}_z}(t) \\ &
\times\Big[
\xi_{\mathrm{sw}}
+
(1-\xi_{\mathrm{sw}})
\mathbf{1}\!\{v_c(t)=v_c(t-1)\}
\Big],
\label{eq:lambda_ctl}
\end{split}
\end{equation}\endgroup
where $\xi_{\mathrm{sw}}\in(0,1)$ denotes the residual inference after controller switching. Hence, if the same center UAV remains active in consecutive slots, the weighting term equals $1$, whereas after switching the controller, it becomes $\xi_{\mathrm{sw}}$, thereby reducing inference accumulation.

Here, $\lambda_{\mathrm{CTL}}^{\max}$ denotes the maximum inference rate under the worst-case persistent control plane exposure, i.e., when the same center UAV remains active across consecutive slots and its control transmissions are consistently inferable throughout the observation window. Therefore, $\lambda_{\mathrm{CTL}}$ increases when the control plane is more frequently exposed and the same controller persists over time, whereas switching the controller reduces the temporal consistency of the observations and lowers the effective accumulation rate of control plane inference.

Accordingly, $\lambda_{\mathrm{CTL}}^{\max}$ is determined from a reference worst-case inference probability $P_{\mathrm{CTL}}^{\mathrm{ref}}(T_{\mathrm{obs}})$ over the observation window $T_{\mathrm{obs}}$ as
\begin{equation}
\lambda_{\mathrm{CTL}}^{\max}
=
-\frac{1}{T_{\mathrm{obs}}}
\ln\!\left(1-P_{\mathrm{CTL}}^{\mathrm{ref}}(T_{\mathrm{obs}})\right).
\label{eq:lambda_ctl_max}
\end{equation}

Equations \eqref{eq:fusion_detection}--\eqref{eq:lambda_ctl_max} capture a stronger passive adversary and show that transmissions may remain covert at the PHY level while still becoming increasingly predictable over time. In particular, control packets must themselves remain covert, and even when they are not reliably decoded, their repeated timing, RAT selection, and controller-switching patterns may still increase $P_{\mathrm{CTL}}(T)$. Therefore, the control plane must be designed to be compact and inference-aware, while the network relies on backup and reconfiguration strategies to reduce the predictability of cross-technology offloading and control decisions under long-term multi-RAT observation.

\subsection{Backup and Swarm Reconfiguration Strategies}
To increase the probability that Alice $i$ has a covert data link available, we consider backup strategies including backup channels, backup Bobs, and backup protocols. We define the set of backup channels between Alice $i$ and Bob $j$ on protocol $z$ as $\Theta'_z=\{1,...,\vartheta'_z,...,H'_z \}$. We also define a set of backup receivers (Bobs) for each Alice $i$ on protocol $z$ as $\mathcal{J}'=\{1,...,j',..., J' \}$, and a set of backup protocols as $\mathcal{Z}'=\{1,...,z',..., Z'\}$.
The seven backup strategies are illustrated in Fig.~2 and indexed by $\mu\in\{1,\ldots,7\}$, while $\mu=0$ denotes the case without backups. Alice will choose the backup
strategy based on resource availability and cost.

\textit{a) Backup channels in the same protocol $z$ ($\mu=1$):}
The covert link availability probability between Alice $i$ and Bob $j$ using channel $\vartheta_z$ or any backup channel $\vartheta_z'\in\Theta_z'$ is
\begin{equation}
\begin{split}
l_{ij}^{\vartheta_z\cup\Theta_z'}&(t)
=
l_{ij}^{\vartheta_z}(t)
+
\left(1-\beta_{ij}^{\vartheta_z}(t)\right)\\
 & \times \sum_{\substack{\vartheta_z'\in\Theta_z'\\ \vartheta_z'\neq \vartheta_z}}
\beta_{ij}^{\vartheta_z'}(t)\,n_j(t)
\prod_{\vartheta_z''<\vartheta_z'}\left(1-\beta_{ij}^{\vartheta_z''}(t)\right)
\end{split}
\label{eq:backup_channels}
\end{equation}
\textcolor{black}{where the first term is the link availability probability $l^{\vartheta_{z}}_{ij}(t)$ without any backups as defined in (\ref{eq: available-channel-p}), and the second term is the probability that the channel $\vartheta_{z}$ is not available, $(1-\beta_{ij}^{\vartheta_{z}})$, and there is an available link between Alice $i$ and Bob $j$ on a backup channel $\vartheta'_{z}$ for covert transmission. $\vartheta''_{z}$ is the index of the channel backup trial.}

\textit{b) Backup Bobs in the same protocol $z$ ($\mu=2$):}
The covert link availability probability between Alice $i$ and Bob $j$ or a backup Bob $j'\in \mathcal{J}_z'$ on channel $\vartheta_z$ is
\begin{equation}
\begin{split}
l_{i,j\cup J_z'}^{\vartheta_z}&(t)
=
l_{ij}^{\vartheta_z}(t)
+
\left(1-n_j(t)\right)\\
&\times\sum_{\substack{j'\in \mathcal{J}_z'\\ j'\neq j}}
\beta_{ij'}^{\vartheta_z}(t)\,n_{j'}(t)
\prod_{j''<j'}\left(1-n_{j''}(t)\right).
\end{split}
\label{eq:backup_bobs}
\end{equation}
\textcolor{black}{where the first term is given in (\ref{eq: available-channel-p}), and the second term is the probability that Bob $j$ is not available on channel $\vartheta_z$, $(1-n_j)$, and the probability that there is a link available to a backup Bob $j'$ on that channel for covert transmission. $j''$ is the index of the Bob backup trial.}

\textit{c) Backup channels and backup Bobs in the same protocol $z$ ($\mu=3$):}
The covert link availability probability between Alice $i$ and Bob $j$ using backup channels and backup Bobs is
\begin{align}
l_{i,j\cup J_z'}^{\vartheta_z\cup\Theta_z'}(t)
&=
l_{ij}^{\vartheta_z\cup\Theta_z'}(t)
+
l_{i,j\cup J_z'}^{\vartheta_z}(t)
-
l_{ij}^{\vartheta_z}(t) +
\left(1-\beta_{ij}^{\vartheta_z}(t)\right)\nonumber\\
&\times\left(1-n_j(t)\right)
\sum_{\substack{\vartheta_z'\in\Theta_z'\\ \vartheta_z'\neq \vartheta_z}}
\sum_{\substack{j'\in \mathcal{J}_z'\\ j'\neq j}}
\beta_{ij'}^{\vartheta_z'}(t)\,n_{j'}(t) \nonumber\\
&\times
\prod_{\vartheta_z''<\vartheta_z'}\left(1-\beta_{ij}^{\vartheta_z''}(t)\right)
\prod_{j''<j'}\left(1-n_{j''}(t)\right).
\label{eq:backup_channels_bobs}
\end{align}
where the first and second terms are given in (\ref{eq:backup_channels}) and (\ref{eq:backup_bobs}), respectively. The third term is defined in (\ref{eq: available-channel-p}), and the fourth term is the probability that channel $\vartheta_{z}$ and Bob $j$ are not available, and there is a link available between Alice $i$ and backup Bob $j'$ on backup channel $\vartheta'_{z}$. 

\textit{d) Backup protocols / cross-technology offloading ($\mu=4$):}
Let $\Theta=\bigcup_{z'\in Z\cup Z'}\Theta_{z'}$ denote the set of candidate channels across the primary and backup protocols. Then the covert link availability probability under backup protocols is
\begin{equation}
l_{ij}^{\Theta}(t)
=
l_{ij}^{\vartheta_z}(t)
+
\left(1-l_{ij}^{\vartheta_z}(t)\right)
\sum_{\substack{z'\in \mathcal{Z}'\\ z'\neq z}}
l_{ij'}^{\vartheta_{z'}}(t)
\prod_{z''<z'}\left(1-l_{ij''}^{\vartheta_{z''}}(t)\right).
\label{eq:backup_ct}
\end{equation}
where the first term is defined in (\ref{eq: available-channel-p}), and the second term is the probability that the link is not available, $(1-l^{\vartheta_{z}}_{ij}(t))$, and there is an available link between Alice $i$ and Bob $j$ on a backup protocol $z'$ for covert transmission. $z''$ is the index of the protocol backup trial.

The remaining three cross-technology strategies are obtained by combining protocol diversity with backup channels and/or backup Bobs: \emph{backup protocols and channels} ($\mu=5$), \emph{backup protocols and Bobs} ($\mu=6$), and \emph{backup protocols, channels, and Bobs} ($\mu=7$). Since the derivation of these expressions is straightforward from (\ref{eq:backup_channels})-(\ref{eq:backup_ct}), we have omitted them for clarity of presentation. To avoid excessive notation, in the remainder of the paper we use $l_{ij}^{z,\mu}(t)$ to denote the effective covert data link availability under any selected backup strategy $\mu\in\{0,\ldots,7\}$.

An important special case arises when a RAT interface fails. If protocol $\hat z$ becomes unavailable, then the link availability of all candidate links on that interface is set to $l_{ij}^{\vartheta_{\hat z}}(t)=0$ for all admissible channels and receivers. Consequently, the cross-technology backup strategies degenerate to the corresponding single protocol cases, i.e., $\mu=5\rightarrow\mu=1$, $\mu=6\rightarrow\mu=2$, and $\mu=7\rightarrow\mu=3$.

In addition to link-level backups, the network employs a token-based role-switching mechanism described in Section V to preserve covert coordination after a center-UAV failure. Rather than keeping a fixed controller role for long periods, the token mechanism allows a designated sub-UAV to assume the center-UAV function, thereby maintaining control and reducing persistent center-role correlation under long-term passive observation.

\subsection{Robust Covert Connectivity}
We define robust covertness as the ability of the network to remain covert in both data transmission and signaling under dynamic conditions such as, Alice’s mobility, channel variability, and the presence of Willies.
To provide robust covert connectivity across the UAV swarm, we must account for the degradation caused by long-term passive inference. Even if covert data and control connectivity are available at a given time, repeated exposure to communication and control patterns may gradually reduce future covertness. %
Let $l^{z,\mu}_{ij}(t)$ denote the covert data link availability between Alice $i$ and Bob $j$ at time slot $t$, under the backup strategy $\mu$ obtained from (\ref{eq:backup_channels})-(\ref{eq:backup_ct}). First, we obtain the probability of robust covertness $\rho_{v}$ in a UAV-swarm $v$ as the probability of robust data transmission $\rho_{tx,v}$ and control covertness $\rho_{sg,v}$. These probabilities are obtained as the average probability that Alice
has at least one covert link available for data transmission and
center UAV $v$ has at least one covert control link available,
respectively,
\begin{equation}
\rho_{tx,v}
=
\frac{1}{TI}\sum_{t=1}^{T}\sum_{i\in \mathcal{I}_v}\upsilon_{tx,i}(t)
\label{eq:rho_tx}
\end{equation}
\begin{equation}
\upsilon_{tx,i}(t)
=
1-\prod_{z\in \mathcal{Z}}\prod_{j\in \mathcal{J}_z}\left(1-l_{ij}^{z,\mu}(t)\right)
\label{eq:v_tx}
\end{equation}
where $\mathcal{I}_v$ denotes the set of Alices coordinated by center UAV $v$ and $\upsilon_{tx,i}(t)$ is the probability that Alice $i$ has at least one covert offloading opportunity.
Similarly, 
\begin{equation}
\rho_{sg,v}
=
\frac{1}{TI}\sum_{t=1}^{T}\sum_{i\in \mathcal{I}_v}\upsilon_{sg,i}(t)
\label{eq:rho_sg}
\end{equation}
\begin{equation}
\upsilon_{sg,i}(t)
=
1-\prod_{z\in \mathcal{Z}}\prod_{\hat{\vartheta}_z \in \hat{\Theta}}\left(1-l_{vi}^{\hat{\vartheta}_z}(t)\right)
\label{eq:v_sg}
\end{equation}
where $\upsilon_{sg,i}(t)$ is the probability that Alice $i$ can receive covert control signaling from center UAV $v$ and $l_{vi}^{\hat{\vartheta}_z}(t)$ is the covert control link availability obtained in (\ref{eq: available-channel-s}).

Then, the robust covertness probability of swarm $v$ is
\begin{equation}
\rho_v
=
\rho_{tx,v}\rho_{sg,v}.
\label{eq:rho_v}
\end{equation}

When covert control signaling is unavailable, the network may still sustain covert data transmission over a finite horizon, provided that data connectivity is preserved, payload confidentiality is maintained, and long-term control-plane inference remains limited. Let $P_{\mathrm{EAV}}\in[0,1]$ denote the probability that a passive adversary successfully decodes the covert data payload on the utilized links. Then, the temporal robust covert data-transmission probability is defined as
\begin{equation}
\breve{\rho}_{tx,v}(T)
=
\rho_{tx,v}
\left(1-\rho_{sg,v}\right)
\left(1-P_{\mathrm{EAV}}\right)
\left(1-P_{\mathrm{CTL}}(T)\right).
\label{eq:rho_breve}
\end{equation}

Equation \eqref{eq:rho_breve} quantifies the probability that swarm $v$ can sustain covert data transmission over a horizon $T$ despite the unavailability of timely covert control signaling. Specifically, it jointly captures the effects of data-plane covert connectivity through $\rho_{tx,v}$, control unavailability through $(1-\rho_{sg,v})$, payload confidentiality through $(1-P_{\mathrm{EAV}})$, and resilience against long-term control-plane inference through $(1-P_{\mathrm{CTL}}(T))$. Here, $P_{\mathrm{CTL}}(T)$ reflects the inference capability of the global Willie based on previously observed control-signaling patterns, including those associated with cross-technology coordination.

\section{Robust Covert Offloading Problem Formulation}

Our goal is to minimize the AoRCI and the communication cost required to collect, process, and covertly offload the data generated by each IoT device to the corresponding Bob. For notational compactness, we unify single-technology and cross-technology offloading decisions $o^z_{ij,k}(t)$ and $o^{zz'}_{ij,k}(t)$ by using $o_{ij,k}^{z,\mu}(t)$ to denote the offloading decision for a packet generated by IoT device $k$ under protocol $z$, where $\mu$ denotes the adopted backup offloading strategy.

We define the AoRCI of IoT device $k$ operating on protocol $z$ at time $t$ as
\begin{equation}
A_k^z(t)=t-t_{g,k}^z,
\label{eq:arci}
\end{equation}
where $t_{g,k}^z$ is the generation time of the latest packet from device $k$ that has been successfully delivered to the corresponding Bob under the proposed robust covertness model.

Since the AoRCI decreases only when an offloaded packet is successfully delivered while preserving robust covertness, we define the covert service probability of offloading the packet of device $k$ from Alice $i$ to Bob $j$ under backup strategy $\mu$ by jointly accounting for data link availability, covert control availability, payload confidentiality, and long-term control plane inference as
\begin{equation}
\begin{split}
\eta_{ij,k}^{z,\mu}(t)
&=
l_{ij}^{z,\mu}(t)
\Big[
\upsilon_{sg,i}(t)
+
\left(1-\upsilon_{sg,i}(t)\right)\\
&\times\left(1-P_{\mathrm{EAV}}\right)
\left(1-P_{\mathrm{CTL}}(t)\right)
\Big],
\end{split}
\label{eq:eta}
\end{equation}
where $l_{ij}^{z,\mu}(t)$ is obtained from (\ref{eq:backup_channels})--(\ref{eq:backup_ct}) under backup strategy $\mu$, $\upsilon_{sg,i}(t)$ is given by (\ref{eq:v_sg}), $P_{\mathrm{EAV}}$ denotes the eavesdropping probability, and $P_{\mathrm{CTL}}(t)$ is obtained from (\ref{eq:pctl}).

The probability that device $k$ is successfully served in slot $t$ is then given by
\begin{equation}
s_k^z(t)
=
\sum_{i \in \mathcal{I}}\sum_{j \in \mathcal{J}}\sum_{\mu=0}^{7}
o_{ij,k}^{z,\mu}(t)\,
\eta_{ij,k}^{z,\mu}(t),
\label{eq:service_prob}
\end{equation}
where $s_k^z(t)\in[0,1]$ since at most one offloading action can be selected for a packet in each slot.

Accordingly, the expected AoRCI evolution is
\begin{equation}
\bar{A}_k^z(t+1)
=
\left(1-s_k^z(t)\right)\left(A_k^z(t)+1\right)
+
s_k^z(t)\left((t+1)-g_k^z(t)\right),
\label{eq:expected_arci}
\end{equation}
where $g_k^z(t)$ is the generation time of the packet successfully received at Bob in slot $t$. Hence, if no successful robust covert delivery occurs, the AoRCI increases by one; otherwise, it is updated according to the generation time of the newly received packet.

Next, we define the communication cost. The execution energy for locally processing a packet of size $d_k^z$ at Alice $i$ is $d_k^zE_{exe,i}$. Let $E_{off,i}^z(d_k^z+\epsilon_k)$ denote the offloading energy on protocol $z$, where $\epsilon_k$ accounts for the additional data after  processing. A risk weighted cost $\beta_{co}\geq 0$ proportional to the probability of covert failure is introduced to penalize for covert outage. Specifically, the expected offloading energy is
\begin{equation}
\bar{E}_{off,ij,k}^{z,\mu}(t)
=
E_{off,i}^z(d_k^z+\epsilon_k)
\left[
1+\beta_{co}\left(1-\eta_{ij,k}^{z,\mu}(t)\right)
\right].
\label{eq:expected_offload_energy}
\end{equation}

The total communication cost of serving IoT device $k$ by Alice $i$ on protocol $z$ is
\begin{equation}
\begin{split}
cost_{ik}^z&(t)
=
\gamma\,e_{ik}^{z,q}(t)d_k^zE_{exe,i}\\
&+
\sum_{j=1}^{J}\sum_{\mu=0}^{7}
o_{ij,k}^{z,\mu}(t)
\left[
\gamma\,\bar{E}_{off,ij,k}^{z,\mu}(t)
+
price_{\mu}
\right],
\label{eq:cost}
\end{split}
\end{equation}
where $\gamma>0$ weights the communication energy terms, $e_{ik}^{z,q}(t)$ and $o_{ij,k}^{z,\mu}(t)$ are the execution and offloading indicators, respectively, and $price_{\mu}$ is the cost of using backup strategy $\mu$ (with $price_{0}=0$).

The resulting AoRCI and cost minimization problem to optimize $\boldsymbol{C}=[c_{ik}^z]$, execution $\boldsymbol{E}=[e_{ik}^{z,q}]$, and offloading $\boldsymbol{O}=[o_{ij,k}^{z,\mu}]$ under backup strategy $\mu$, and the power allocation for Alice's transmission $\boldsymbol{p}=[p_i]$  is formulated as
\begin{equation}
\min_{\mathbf{C},\mathbf{E},\mathbf{O},\mathbf{p}}
\frac{1}{TK}
\sum_{t=1}^{T}\sum_{z=1}^{Z}\sum_{i=1}^{I}\sum_{k=1}^{K}
\left[
\zeta_1\bar{A}_k^z(t+1)
+
\varrho\zeta_2\,cost_{ik}^z(t)
\right],
\label{op}
\end{equation}
subject to
\begin{equation*}
 (\ref{collection_ki})-(\ref{MMG_Exe}), (\ref{rateeee})-(\ref{Moveeeee}), (\ref{interruption})-(\ref{eq:cost}) 
\end{equation*}
\begin{equation}
\sum_{j=1}^{J}\sum_{\mu=0}^{7}o_{ij,k}^{z,\mu}(t)\leq 1,
\tag{\ref{op}.a}\\
\end{equation}
\begin{equation}
c_{ik}^z(t)+\sum_{q}e_{ik}^{z,q}(t)+\sum_{j=1}^{J}\sum_{\mu=0}^{7}o_{ij,k}^{z,\mu}(t)\leq 1,
\tag{\ref{op}.b}\\
\end{equation}
\begin{equation}
\frac{o_{ij,k}^{z,\mu}(t)p_i(t)P_{i,\max}}{\overline{L}_{i\hat{x}}(t)} \leq P^z_{th,\hat{x}},
\tag{\ref{op}.c}\\
\end{equation}
\begin{equation}
\eta_{ij,k}^{z,\mu}(t)\geq \eta_{\min}\,o_{ij,k}^{z,\mu}(t),
\tag{\ref{op}.d}\\
\end{equation}
\begin{equation}
o_{ij,k}^{z,\mu}(t)\bar{P}_{\mathrm{cout},ij}^{z,\mu}(t)\leq \epsilon_W,
\tag{\ref{op}.e}\\
\end{equation}
\begin{equation}
P_{\mathrm{CTL}}(t)\leq \epsilon_{\mathrm{CTL}},
\tag{\ref{op}.f}\\
\end{equation}
\begin{equation}\tag{\ref{op}.g}
    c_{ik}^z, e_{ik}^{z,q}, o_{ij,k}^{z,\mu} \in \{0,1\},  \     \forall i \in \mathcal I,  \forall j \in \mathcal J, \forall z \in \mathcal Z, \forall k \in \mathcal K
\end{equation}
\begin{equation}\tag{\ref{op}.h}
      p_i \in [0,1], \     \forall i \in \mathcal I
\end{equation}
where $\zeta_1$ and $\zeta_2$ are the weighting factors for $\bar{A}^z_{k}(t)$ and $cost^z_{ik}(t)$, respectively, with $\zeta_1 + \zeta_2 = 1$, and $\varrho$ is a scaling factor. 
Constraint (\ref{op}.a) ensures that each packet is offloaded to at most one Bob in each time slot. Constraint (\ref{op}.b) enforces that Alice $i$ can either collect, execute, or offload on protocol $z$ in a slot. 
The constraint (\ref{op}.c) ensures that the allocated power $p_i(t)$ for Alice $i$'s transmission does not exceed the received power threshold at the nearest Willie $\hat{x}$ working on the same interface, which is required to achieve covertness, as described in Section II.C.  
Constraint (\ref{op}.d) guarantees that a selected offloading decision satisfies a minimum robust covert service level $\eta_{\min}$, which is related to data and control link availability. Constraint (\ref{op}.e) enforces covertness against the global Willie with maximum admissible detection probability $\epsilon_W$, while (\ref{op}.f) limits the long-term control link inference risk not to exceed $\epsilon_{\mathrm{CTL}}$. 
Finally, constraints (\ref{op}.g) and (\ref{op}.h) summarize the decision variables. 

Because link availability, global Willie detection, control link inference, AoRCI, and energy cost evolve with UAV mobility, queue states, and past decisions, problem \eqref{op} is a stochastic sequential decision problem. Therefore, in the next section we reformulate it as a Markov decision process and solve it using multi-agent reinforcement learning. The statistical covertness requirements in (\ref{op}.e)--(\ref{op}.f) are enforced through a violation penalty during learning.

\section{\textcolor{black}{Collaborative Framework for Robust Covert Communication}}

Reinforcement learning (RL) provides a natural framework for dynamic covert communication, where scheduling, offloading, and power control decisions depend on mobility, interference, topology, and adversarial uncertainty. Prior RL-based studies mainly consider single-technology or simplified network covert settings \cite{10891251,electronics14030446,10706777}. Motivated by this gap, we adopt a multi-agent actor--critic (MAAC) framework to solve the stochastic sequential decision problem in \eqref{op}, whose dynamics are driven by stochastic packet arrivals, Alice mobility, time-varying link conditions, and uncertainty in Willie locations. The resulting policy jointly optimizes data collection, local execution, cross-technology offloading, and power allocation under robust covertness requirements.

\subsection{Markov Decision Process}
\label{sssssssMDP}

We reformulate \eqref{op} as a Markov decision process (MDP) to capture the stochastic system dynamics and enable sequential decision-making for robust covert operation.

\textit{1) States:} \textcolor{black}{The state $\textbf{s}_{i}\left(t\right)$ of Alice $i$ (sub-UAV) is obtained based on the local observations of the environment. This includes information about IoT devices, the status of each buffer, and the fraction of power allocated for offloading to each Bob. The state $\textbf{s}_{v}\left(t\right)$  of the center UAV $v$ comprises the buffer states of each Alice in its cluster, attention weight $b^z_i(t)$ evaluated for each Alice's observation, and the fraction of the power allocated to each Alice.}

\textcolor{black}{\textit{2) Actions:} \textcolor{black}{Each Alice $i$ collects data, executes it locally, and finally offloads it to the respective {Bob} $j$ on interface $z$ using backup strategy $\mu$,}
 $\textbf{a}^z_{i}(t)=[c_{ik}^z(t), e_{ik}^{z,q}(t), o_{ij,k}^{z,\mu}(t)].$ 
 On the other hand, the center UAV $v$ allocates a power fraction $p_i(t)$ to each Alice $i$ within its cluster, $\textbf{a}^z_{v}(t)=[p_i(t)]$.}

\textit{3) Penalty:} \textcolor{black}{We define a global penalty to minimize the AoRCI and cost for all agents. At each time slot $t$, the penalty of each agent $g$ is denoted as $\delta_g(t)= \rm {\zeta_1}\overline{A}(t)+\varrho {\zeta_2} \overline{cost}(t)$, $\forall$ $g \in \{1,.., I,.., I+V\}$, To solve the global optimization of the system, we define the long-term penalty as $\Delta_g(t)= \sum_{l=0}^{T}\kappa^l \delta_g(t+l)$, where $T$ denotes the length of the time window and the penalty decay is \textcolor{black}{$\kappa\in[0,1]$.}}

\textit{4) Transition Policies:} 
To represent the interactions among entities in the network, we use
$\mathcal{D}(\{\boldsymbol{s}_{g}(t+1)\}|\{\boldsymbol{s}_{g}(t)\},\{\boldsymbol{a}_{g}(t)\}$, $\forall g\in \{1,.., I,.., I+V\}$.\\

 \begin{figure*} [tb]
\includegraphics[width=0.8\linewidth]{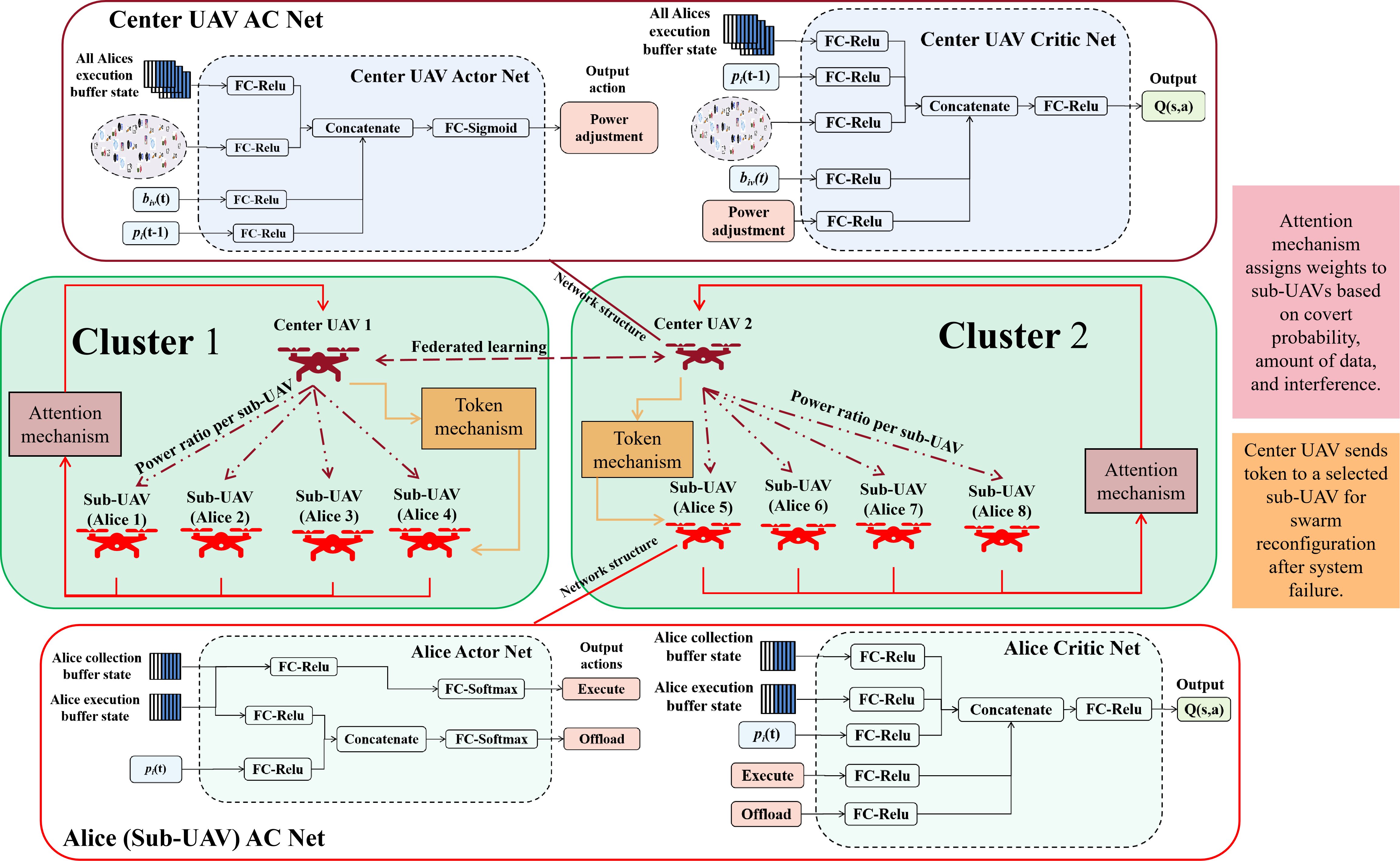}
 \centering 
 \caption{Covert cross-technology collaborative learning architecture. 
 } 
 \label{Fig-3} 
 \vspace{-1em}
 \end{figure*}

\begin{algorithm} 
	\caption{\textcolor{black}{Covert Cross-technology Collaborative Algorithm (cluster-MAAC-attention)}}\textcolor{red}{}\textcolor{orange}{}
    \begin{algorithmic}[1]
		\State \textbf{Initialize:} Hyperparameters of learning algorithms, the primary networks' weights $\boldsymbol{\theta}_i$, $\boldsymbol{\theta}_v$, $\boldsymbol{\phi}_i$, $\boldsymbol{\phi}_v$ and target networks: $\boldsymbol{\theta}'_i \leftarrow\boldsymbol{\theta}_i$, \textcolor{black}{$\boldsymbol{\theta}'_v \leftarrow\boldsymbol{\theta}_v$}, \textcolor{black}{$\boldsymbol{\phi}'_i \leftarrow\boldsymbol{\phi}_i$, $\boldsymbol{\phi}'_v \leftarrow\boldsymbol{\phi}_v$}
	    \State \textbf{for} epoch $t=1$ to $T_{max\_epoch}$ \textbf{do}
	    \State \quad Generate $\nu\in[0,1]$ randomly;
	    \State \quad \textbf{for} each agent $g$ in $\{1,....,I,....,I \textcolor{black}{+V}\}$  \textbf{do}
	    \State \quad \quad\textbf{if} $|\boldsymbol{\mathcal{B}}[g]|<B$ or $\nu< \epsilon$ \textbf{then}
	    \State \quad \quad\quad Choose actions $\boldsymbol{a}_g (t)$ randomly; 
	    \State \quad \quad \textbf{else}
	    \State \quad \quad\quad Ensemble local observation and states: $\boldsymbol{s}_g(t)$;
	    \State \quad \quad\quad Set actions: $\boldsymbol{a}_g(t)$ = $\mathcal{A}_g(\boldsymbol{s}_g(t);\boldsymbol{\theta}_g)$
	    \State \quad \quad \textbf{end if}
        \State \quad \quad \textbf{if} \textcolor{black}{$g >I$}
        \State \quad \quad \quad \textcolor{black}{Calculate the attention weight $b_{vi}(t)$;}
        \State \quad \quad \textbf{end if}
	    \State \quad \textbf{end for}
	    \State \quad Interact with environment and obtain $\delta(t), \boldsymbol{s'}(t+1); $
	    \State \quad Add $\{\boldsymbol{s},\boldsymbol{a},\delta,\boldsymbol{s'}\}$ into $\boldsymbol{\mathcal{B}}$;
	    \State \quad \textbf{for} each agent $g$ in $[1,....,I,....,I  \textcolor{black}{+V}]$  \textbf{do}
	    \State \quad \quad\textbf{if} $|\boldsymbol{\mathcal{B}}[g]|\geq B$ \textbf{then}
	    \State \quad \quad\quad Sample \{$\boldsymbol{s}_g,\boldsymbol{a}_g,\delta_g,\boldsymbol{s}'_g$\} from $\boldsymbol{\mathcal{B}}$[$g$];
	    \State \quad \quad\quad Predict new actions: $\boldsymbol{a}'_g$ = $\mathcal{A'}_g(\boldsymbol{s}'_g; \boldsymbol{\theta'}_g)$ ;
	    \State \quad \quad\quad Predict new $Q$-value: 
	    \State \quad \quad\quad Q$'$($\boldsymbol{s}'{}_g, \boldsymbol{a}'_g)= \mathcal{C'}_g(\boldsymbol{s}'_g, \boldsymbol{a}'_g; \boldsymbol{\phi}'_g)$ and calculate $\hat{y}_g$; 
	    \State \quad \quad\quad  Calculate $l_\mathcal{C}{}_g(\boldsymbol{\phi}_g), l_\mathcal{A}{}_g(\boldsymbol{\theta}_g)$ using (\ref{loss-c}) and (\ref{loss-a});
	    \State \quad \quad\quad Update network weights: 
	    \State \quad \quad\quad \quad\quad $\boldsymbol{\phi}^{t+1}_g \leftarrow \boldsymbol{\phi}^{t}_g - \eta_\mathcal{C}\bigtriangledown_\phi\tilde{l}_\mathcal{C}{}_g(\boldsymbol{\phi}^t_g) $
	    \State \quad \quad\quad\quad\quad $\boldsymbol{\theta}^{t+1}_g \leftarrow \boldsymbol{\theta}^{t}_g - \eta_\mathcal{A}\bigtriangledown_\theta\tilde{l}_\mathcal{A}{}_g(\boldsymbol{\theta}^t_g)$
	    \State \quad \quad\textbf{end if}
	    \State \quad \textbf{end for}
     \State \quad Every $T_u$ steps, update target AC nets' weights by (\ref{par});
     \State \quad Every $E_f$ steps, run center UAV FL updating by (\ref{FL-A});
        \State \textbf{end for}
    	\end{algorithmic} 
    \label{cluster-maac-att}
\end{algorithm}

\begin{algorithm} 
 \caption{Token mechanism} 
    \begin{algorithmic}[1]
		\State \textbf{for} epoch $t=1$ to $T_{max\_epoch}$ \textbf{do}
        \State \quad \textbf{for} each center UAV $v$ in $\{1,...., V\}$ \textbf{do}
        \State \quad\quad \textbf{for} sub-UAV (Alice) $i$ in $\{1,...., Y\}$ \textbf{do}
        \State \quad\quad\quad \textcolor{black}{\textbf{if} $i \leftarrow \arg\min_{i \in \{1,\ldots,Y\}} \varsigma_i^{\mathrm{rec}}(t)$
        }
        \State \quad\quad\quad\quad \textcolor{black}{
        Center UAV $v$ assigns the token to this Alice $i$} 
        \State \quad\quad\quad \textbf{end if}
        \State \quad\quad\quad \textbf{if} Alice $i$ didn't receive the power ratio $p_i(t)$ (center UAV $v$ fails) and has a token \textbf{then}
        \State\quad\quad\quad\quad Alice $i$ becomes the new center UAV $v'$ in this cluster to connect other sub-UAV $i'\in \{1,...., Y-1 \}$.
	    \State \quad\quad\quad \textbf{else if} Alice $i$ didn't receive the power ratio $p_i(t)$ and doesn't have a token \textbf{then}
        \State\quad\quad\quad\quad Alice $i$ still acts as sub-UAV.
        \State \quad\quad\quad \textbf{end if}
        \State \quad\quad \textbf{end for}
        \State \quad \textbf{end for}
        \State \textbf{end for}
    	\end{algorithmic} 
     \label{token-update-policy}
\end{algorithm}

\subsection {Covert Cross-Technology Collaborative Algorithm}

\textcolor{black}{
We build the learning scheme on a multi-protocol MAAC framework with primary and target actor/critic networks \cite{10229195}. To stabilize training, we employ an experience replay buffer of size \(B\) and an \(\epsilon\)-greedy policy to encourage exploration by selecting random actions with probability \(\epsilon\). 
}
\textcolor{black}{
Specifically, as shown in Fig.~\ref{Fig-3}, the actor networks of the center UAV and sub-UAV take the agents' observed states as inputs and process them through ReLU-based multilayer perceptron (MLP) layers, followed by Sigmoid or Softmax output layers to generate actions.
Correspondingly, each critic network concatenates the local state and the action generated by its associated actor, and feeds the combined input to ReLU-based MLP layers to estimate the Q-value $Q(s,a)$. 
The detailed definitions of the states and actions for each agent are provided in Section~\ref{sssssssMDP}.
}
We denote the parameters of the primary actor-network ($\mathcal{A}_g$), primary critic-network ($\mathcal{C}_g$), target actor-network ($\mathcal{A'}_g$), and target critic-network ($\mathcal{C'}_g$) of the $g$-th learning agent as $\boldsymbol{\theta}_g$, $\boldsymbol{\phi}_g$, $\boldsymbol{\theta}_g^{'}$, and $\boldsymbol{\phi}_g^{'}$, respectively. 
The primary networks update the parameters of the target actor and critic networks at every $T_u$ interval
\begin{equation}
\begin{array}{c}
    \label{par}
	\boldsymbol{\theta}'_g=\tau\boldsymbol{\theta}'_g + (1-\tau)\boldsymbol{\theta}_g\\
	\boldsymbol{\phi}'_g=\tau\boldsymbol{\phi}'_g + (1-\tau)\boldsymbol{\phi}_g
\end{array}
\end{equation}
\textcolor{black}{where $\tau \in[0, 1]$ is the mixing weight. The learning rates for the actor and critic networks are written as $\eta_{\mathcal{A}}$ and $\eta_{\mathcal{C}}$, respectively. The critic networks are updated by minimizing the mean squared error (MSE) loss function}
\begin{equation}
    \label{loss-c}
	l_\mathcal{C}{}_g(\boldsymbol{\phi}_g):= E[\,||\mathcal{C}_g(\boldsymbol{s}_g,\boldsymbol{a}_g;\boldsymbol{\phi}_g )-\hat{y}_g||^2]\,
\end{equation}
where
 $  \hat{y}_g =\delta_g+\kappa\mathcal{C}'_g(\boldsymbol{s}'_g, \boldsymbol{a}'_g, \boldsymbol{\phi}'_g)$
\textcolor{black}{, in which $\hat{y}_g$ and $\delta_g$ denote the estimated long-term $Q$ value, and the penalty for each agent respectively. Since we aim to minimize the penalty, the loss function of actor networks is described as follows}
\begin{equation}
    \label{loss-a}
    l_\mathcal{A}{}_g(\boldsymbol{\theta}_g):= \mathcal{C}_g(\boldsymbol{s}_g,\mathcal{A}_g(\boldsymbol{s}_g;\boldsymbol{\theta}_g); \boldsymbol{\phi}_g)
\end{equation} 

\subsection{\textcolor{black}{Attention Weight Algorithm (Att)}}
As shown in Fig. \ref{Fig-3}, the center UAV collaborates with each Alice in its cluster, and observes their status and information to adjust the allocated power.
\textcolor{black}{We consider an attention weight algorithm based on the attention mechanism\cite{9161257} to assist the center UAV $v$ in allocating the power to each sub-UAV Alice $i$. 
The attention weight of Alice $i$ within the cluster $v$ is used to adjust the strategy for Alices by using softmax as}
\begin{equation}
    \textcolor{black}{b_{vi}(t) = softmax(\alpha_{vi}(t)) = \frac{\exp(\alpha_{vi}(t))}{\sum_{m=1}^{Y} \exp(\alpha_{vm}(t))}}
    \label{eq:att}
\end{equation}
where $\alpha_{vi}(t)$ is the attention score of Alice $i$ in cluster $v$, 
$\alpha_{vi}(t) = \varpi_1 B^z_{i, exe} + \varpi_2 P_{i,max}\cdot p_i(t-1) + \varpi_3 \sum\limits_{z' \in\mathcal{Z}^I, z'\neq z } \sum\limits_{i'}\chi^{z'}_{i'j}$, and \textcolor{black}{$B^z_{i, exe}$ is the amount of data in the execution buffer, $P_{i,max}\cdot p_i(t-1)$ is the power allocated to Alice $i$, and $\chi^{z'}_{i'j}$ is the interference power that each Alice $i'$ causes to Bob $j$.}

\textcolor{black}{We define the weight matrix \textbf{$\Pi$}=\{ $\varpi_1$, $\varpi_2$, $\varpi_3$ \} with coefficients $\varpi_1$, $\varpi_2$, and $\varpi_3$ allocated to each of the previous terms in the attention score to indicate their relevance, $\varpi_1+ \varpi_2+\varpi_3=1$. Then, each cluster UAV $v$ inputs the attention weight of its Alices into its actor network through an attention weight list. 
The final weighted sum $\sum_{i=1}^{Y} b_{vi}(t) \cdot s_i(t)$, where $s_i(t)$ refers to each entry of Alice's state vector and $Y$ is the number of sub-UAVs, is then completed in the neural network model. 
It serves as the input for the next layer of the network, thereby realizing the mutual cooperation of the agents within the cluster.}

\subsection{\textcolor{black}{Center UAV Federated Learning (FL) Mode}}

\textcolor{black}{The center UAVs collaborate through FL, as shown in Fig.~\ref{Fig-3}. Following the concept in \cite{10.1145/3298981}, each center UAV periodically exchanges model parameters with the other center UAVs. In this way, each center UAV incorporates knowledge learned in other network regions (clusters), which improves coordination across clusters and promotes globally better decisions.}
Each center UAV $v$ 
preserves the parameters with weight $\omega$ and mixes the parameters of other center UAVs as
\begin{equation}
\begin{aligned}
	\label{FL-A}
 \boldsymbol{\theta}^{t+1} =  \boldsymbol{\theta}^{t}\cdot \boldsymbol{\Omega}
\end{aligned}
\end{equation}
where $\boldsymbol{\theta}^t=[\boldsymbol{\theta}^t_1,.., \boldsymbol{\theta}^t_V]$ denotes the vector of all center UAV agents' actor networks at the $t$-th learning epoch, respectively, and $\boldsymbol{\Omega}$ is the federated updating matrix of the center UAV \cite{10000972}, 

\begin{equation}\small
\renewcommand{\arraystretch}{1.8}
\boldsymbol{\Omega} = \begin{bmatrix}
\omega & \hspace{10pt} \frac{1 - \omega}{V - 1} & \hspace{10pt} \frac{1 - \omega}{V - 1} & \hspace{10pt} \cdots & \hspace{10pt} \frac{1 - \omega}{V - 1} \\
\hspace{10pt} \frac{1 - \omega}{V - 1} & \omega & \hspace{10pt} \frac{1 - \omega}{V - 1} & \hspace{10pt} \cdots & \hspace{10pt} \frac{1 - \omega}{V - 1} \\
\hspace{10pt} \frac{1 - \omega}{V - 1} & \hspace{10pt} \frac{1 - \omega}{V - 1} & \omega & \hspace{10pt} \cdots & \hspace{10pt} \frac{1 - \omega}{V - 1} \\
\vdots & \vdots & \vdots & \ddots & \vdots \\
\hspace{10pt} \frac{1 - \omega}{V - 1} & \hspace{10pt} \frac{1 - \omega}{V - 1} & \hspace{10pt} \frac{1 - \omega}{V - 1} & \hspace{10pt} \cdots & \omega \\
\end{bmatrix}
\label{fl-matrix}
\end{equation}
\textcolor{black}{where $\omega$ serves as the federated learning weighting factor. Every $E_f$ learning epoch, all center UAV agents keep their parameters of actor-network with weights $\omega$ and run the federated update to exchange the parameters of other center UAVs' actor networks with weight ($1-\omega$).}
Our covert cross-technology collaborative algorithm (cluster-MAAC-attention) is described in Algorithm \ref{cluster-maac-att}, where agents learn the optimal policies while the system works continuously.

\subsection{Token Mechanism}
\textcolor{black}{
As shown in Fig. \ref{Fig-3}, since the center UAV is critical for cluster coordination in the learning process, a failure recovery mechanism is required in the event of a center UAV failure.
}
To achieve this, we have designed a center UAV update strategy named token mechanism, which we incorporate into our algorithm as a cluster-MAAC-attention-token.
\textcolor{black}{
In each cluster, the center UAV $v$ not only sends the power strategy $p_i(t)$ to each sub-UAV (Alice) $i$, but also selects a token holder as the backup center UAV. The token is assigned according to a recovery priority that jointly captures the candidate's relative location and current penalty. 
For each sub-UAV $i \in \{1,\ldots,Y\}$, the normalized recovery score is defined as $\varsigma_i^{\mathrm{rec}}(t)=\frac{\sum_{i'=1}^{Y-1} d_{ii'}(t)}{2\sum_{i=1}^{Y}\sum_{i'=1}^{Y-1} d_{ii'}(t)}+\frac{\delta_i(t)}{2\sum_{i=1}^{Y}\delta_i(t)}$, where $\delta_i(t)$ is the instantaneous penalty defined in Section~V-A. One smaller score indicates a better backup-controller candidate.
}
\textcolor{black}{
Once the center UAV $v$ fails, the sub-UAVs in the cluster no longer receive power policy updates. The token holder then becomes the new center UAV $v'$ and reconnects the remaining sub-UAVs to rebuild the cluster and resume training. Each sub-UAV maintains two neural networks: one for its normal sub-UAV role and the other for the backup center-UAV role. This is described in Algorithm \ref{token-update-policy}.
}

\textcolor{black}{%
\textcolor{black}{In cluster-MAAC-attention algorithm without the token mechanism, we consider a failure case that}
when the center UAV fails at $t_{failure}$, the sub-UAVs in the swarm will transmit with a fixed power (until reconfiguration occurs), $p_i(t)=p_i(t_{failure}),  t_{failure} \leq t < t_{reconf} $. 
If $p_i(t_{failure})$ is less than the minimum transmission power $P_{min, i}(t)$ required for the communication between Alice $i$ and Bob $j$, the transmission will fail. The probability that the transmission is interrupted in this case can be obtained as in (\ref{eq: p-link}) by updating the transmission range $tr_i(t_{failure})$ with $p_i(t_{failure})$.}

\textcolor{black}{In addition, we define the delay to reconfigure the swarm $delay_{reconf}=delay_{center}+delay_{update}$ after the center UAV fails at time $t_{failure}$, which includes the time to find a new center UAV $delay_{center}$, and adjust the action strategy $delay_{update}$.}

\subsection{\textcolor{black}{Complexity Analysis}} 
\textcolor{black}{Since both the actor and critic networks of our agents are implemented using the same architecture, each network is modeled as a MLP consisting of 
$\hat{L}$
fully connected layers. For each fully connected layer $h$, the number of input neurons is denoted by $\hat{n}_{h-1}$ and the number of output neurons by $\hat{n}_{h}$. Hence, for an $\hat{L}$-layer network, the complexity is }  %
\textcolor{black}{
$\Upsilon= \sum_{h=1}^{\hat{L}}\hat{n}_{h-1}\hat{n}_{h}$
}
\textcolor{black}{
where $\hat{n}_{0}$ and $\hat{n}_{\hat{L}}$ denote the numbers of neurons in the input layer (corresponding to the number of input observation parameters) and the output layer (corresponding to the action size), respectively.
Let
$\Upsilon^{\mathcal{A}}_{g}$, and $\Upsilon^{\mathcal{C}}_{g}$ 
 denote the complexity of the actor and critic network for agent $g$, respectively.}
\textcolor{black}{Therefore, the time complexity of our algorithm is}
\textcolor{black}{
    $T_{max\_epoch} (I+V)(\Upsilon^{\mathcal{A}}_{g}+\Upsilon^{\mathcal{C}}_{g})$
}
\textcolor{black}{
where $ T_{max\_epoch}$ is the maximum number of epochs, $I$ and $V$ are the number of Alices and center UAVs in the network, respectively.
Therefore, the overall time complexity grows linearly with the number of Alices and center UAVs, indicating that the proposed algorithm remains computationally scalable as the UAV swarm size increases.
}

\begin{table}[tp!]
\centering
\caption{\textcolor{black}{Main parameter settings.}}
\setlength{\tabcolsep}{0.65mm}{
 \resizebox{0.5\textwidth}{!}{
\begin{tabular}{|cccc|}
\hline
\multicolumn{1}{|c|}{\textbf{Parameter}}   & \multicolumn{1}{c|}{\textbf{Value}}  & \multicolumn{1}{c|}{\textbf{Parameter}} & \textbf{Value}       \\ \hline
\multicolumn{1}{|c|}{$\lambda_k$, $\varphi^k_G$}                 & \multicolumn{1}{c|}{500b/slot, 0.2} & \multicolumn{1}{c|}{$P_k$, $P_i$\textcolor{black}{, $P_{ctrl,v}$}}         & 0.2W, 0.2W\textcolor{black}{, 0.2 W}               \\ \hline
\multicolumn{1}{|c|}{$r^i_{move}$, $r_{off}$}    & \multicolumn{1}{c|}{6 m, 50 m}         & \multicolumn{1}{c|}{$\kappa$, $\tau$, $\epsilon$}                  & 0.85, 0.8, 0.2 \cite{9426913}                \\ \hline
\multicolumn{1}{|c|}{$r^i_{col,ZigBee}$}   & \multicolumn{1}{c|}{50 m}              & \multicolumn{1}{c|}{$B^z_{col,i}$, $\zeta_2$}                  &  8, 0.5                 \\ \hline
\multicolumn{1}{|c|}{$r^i_{col,Cellular}$} & \multicolumn{1}{c|}{60 m}              & \multicolumn{1}{c|}{$B^z_{ exe,i}$, $\zeta_1$}                  &   8, 0.5                \\ \hline
\multicolumn{1}{|c|}{$r^i_{col,WiFi}$}     & \multicolumn{1}{c|}{30 m}              & \multicolumn{1}{c|}{$T_u$, $E_f$ }         & 8 \cite{9426913}                   \\ \hline
\multicolumn{1}{|c|}{$r^i_{col,LoRa}$}     & \multicolumn{1}{c|}{80 m}              & \multicolumn{1}{c|}{$\eta_\mathcal{A}$, $\eta_\mathcal{C}$ }           &$1$ $\times$10$^{-3}$, $2$ $\times$10$^{-3}$ \cite{9426913} \\ \hline
\multicolumn{1}{|c|}{$\varpi_1$, $\varpi_2$, $\varpi_3$}            & \multicolumn{1}{c|}{0.3, 0.4, 0.3}            & \multicolumn{1}{c|}{$\gamma$}                  & 100                   \\ \hline
\multicolumn{1}{|c|}{$W^{ZigBee}$,  $W^{Cellular}$}            & \multicolumn{1}{c|}{20 MHZ, 80 MHZ}            & \multicolumn{1}{c|}{$B$, $\varrho$}                  & 32, 0.0008                   \\ \hline
 \multicolumn{1}{|c|}{$W^{WiFi}$,  $W^{LoRa}$}              & \multicolumn{1}{c|}{60 MHZ, 500 KHZ}           & \multicolumn{1}{c|}{$N_i$, $N_j$}          &  -130dB \cite{9426913}         \\ \hline
\multicolumn{1}{|c|}{$f_{Zigbee}$,  $f_{Cellular}$}              & \multicolumn{1}{c|}{915MHZ, 5GHZ}           & \multicolumn{1}{c|}{$f_{WiFi}$,  $f_{LoRa}$}          & 2.4GHz, 433MHz         \\ \hline
\multicolumn{1}{|c|}{$T_{max\_epoch}$}              & \multicolumn{1}{c|}{50000 }           & \multicolumn{1}{c|}{$\omega$, $P_{th,x_0}$}          & 0.4, 0.3       \\ \hline
\end{tabular}}}
\label{tab: Main parameter}
\end{table}

\begin{table}[tp!]
    \caption{\textcolor{black}{Comparison of different algorithms.}}
   \label{tab:different algorithms}
    \centering
    \scriptsize
    \setlength{\tabcolsep}{4pt}
    \renewcommand{\arraystretch}{1.0}
    \begin{tabular}{|c|l|c|c|c|c|}
    \hline
    \textbf{ID} & \textbf{Algorithm} & \textbf{Architecture} & \textbf{Att} & \textbf{FL} & \textbf{CT} \\ \hline
    A1 & Cluster-MAAC-attention       & MAAC & Yes & Yes & Yes \\ \hline
    A2 & Cluster-MAAC-attention-no-CT & MAAC & Yes & Yes & No  \\ \hline
    A3 & Cluster-MAAC-FL              & MAAC & No  & Yes & Yes \\ \hline
    A4 & MADDPG                       & MAAC & No  & No  & Yes \\ \hline
    A5 & DDPG-attention               & Actor–critic   & Yes & No  & Yes \\ \hline
    A6 & DDPG                         & Actor–critic   & No  & No  & Yes \\ \hline
    \end{tabular}
    \vspace{-1.5em}
\end{table}
\section{Numerical Results}

\textcolor{black}{We evaluate the proposed framework and cluster-MAAC-attention algorithm in Python/TensorFlow and compare it against the baselines listed in Table~\ref{tab:different algorithms} and different adversarial settings.}
\textcolor{black}{All schemes are implemented to solve the same optimization problem in \eqref{op} and differ only in learning architecture and the availability of CT offloading.}

The baselines include: A2) a no-cross-technology (no-CT) offloading variant of the proposed method, denoted as cluster-MAAC-attention-no-CT; A3) a variant without attention but with federated learning among center UAVs, denoted as Cluster-MAAC-FL and implemented using the MADDPG framework \cite{act10100268} with CT offloading; and existing algorithms adapted to support CT offloading, including A4) MADDPG; A5) DDPG-attention; and A6) DDPG \cite{10443438}.
Moreover, we consider implementations with different backup strategies, reconfiguration mechanisms (Cluster-MAAC-attention-token), and different simulation scenarios to assess covertness and resilience to failures. Unless otherwise stated, simulation parameters are provided in Table \ref{tab: Main parameter}. We have set up the IoT environment on a 300 $\times$ 300 map, including 60 IoT devices of 4 types based on their wireless protocol (i.e. WiFi, LoRa, cellular, and Zigbee). 
\textcolor{black}{Their frequency bands are $f_{WiFi}=2.4 GHz$, $f_{LoRa}=433 MHz$, $f_{Cellular}=5 GHz$, and $f_{Zigbee}=915 MHz$. We follow the A2G channel model in \cite{9426913} with different channel parameters based on real measurements for each wireless protocol  \cite{5384182, s22145397, 1311557, 8614903}.} We assume 8 Alices (sub-UAVs) divided into 2 clusters, 2 center UAVs, 4 APs (Bobs), and 4 Willies, each working on a specific protocol. \textcolor{black}{Alice's maximum offloading radius cannot exceed $r_{off,i}$.}
\textcolor{black}{The hyperparameter settings for the AC network, including the penalty decay~$\kappa$, target update weight~$\tau$, probability of random exploration~$\epsilon$, and the learning rates of the actor and critic networks~$\eta_{\mathcal{A}}$, and $\eta_{\mathcal{C}}$, respectively, follow the configuration in~\cite{9426913} and are summarized in Table~\ref{tab: Main parameter}.} \textcolor{black}{For the actor networks, the center UAV employs a sigmoid activation function at the output layer, while each sub-UAV adopts a softmax activation function to enable discrete action selection. Including the input layer, and the actor and critic networks for both the center UAV and the sub-UAVs are implemented as three-layer and four-layer MLPs, respectively.}
\textcolor{black}{
The attention-score weight vector and FL coefficient are set to $\Pi=\{0.3,0.4,0.3\}$ in \eqref{eq:att} and $\omega=0.4$ in \eqref{fl-matrix}, respectively, since they yield the lowest average penalty among the tested values.
}
\subsection{\textcolor{black}{Cross-Technology Collaboration}}
\begin{figure*}[t]  %
  \captionsetup{font=small}          %
  \captionsetup[sub]{font=small}     %
  \centering
  \subcaptionbox{\label{fig:F3-07.03.24}}{%
    \includegraphics[width=.32\linewidth]{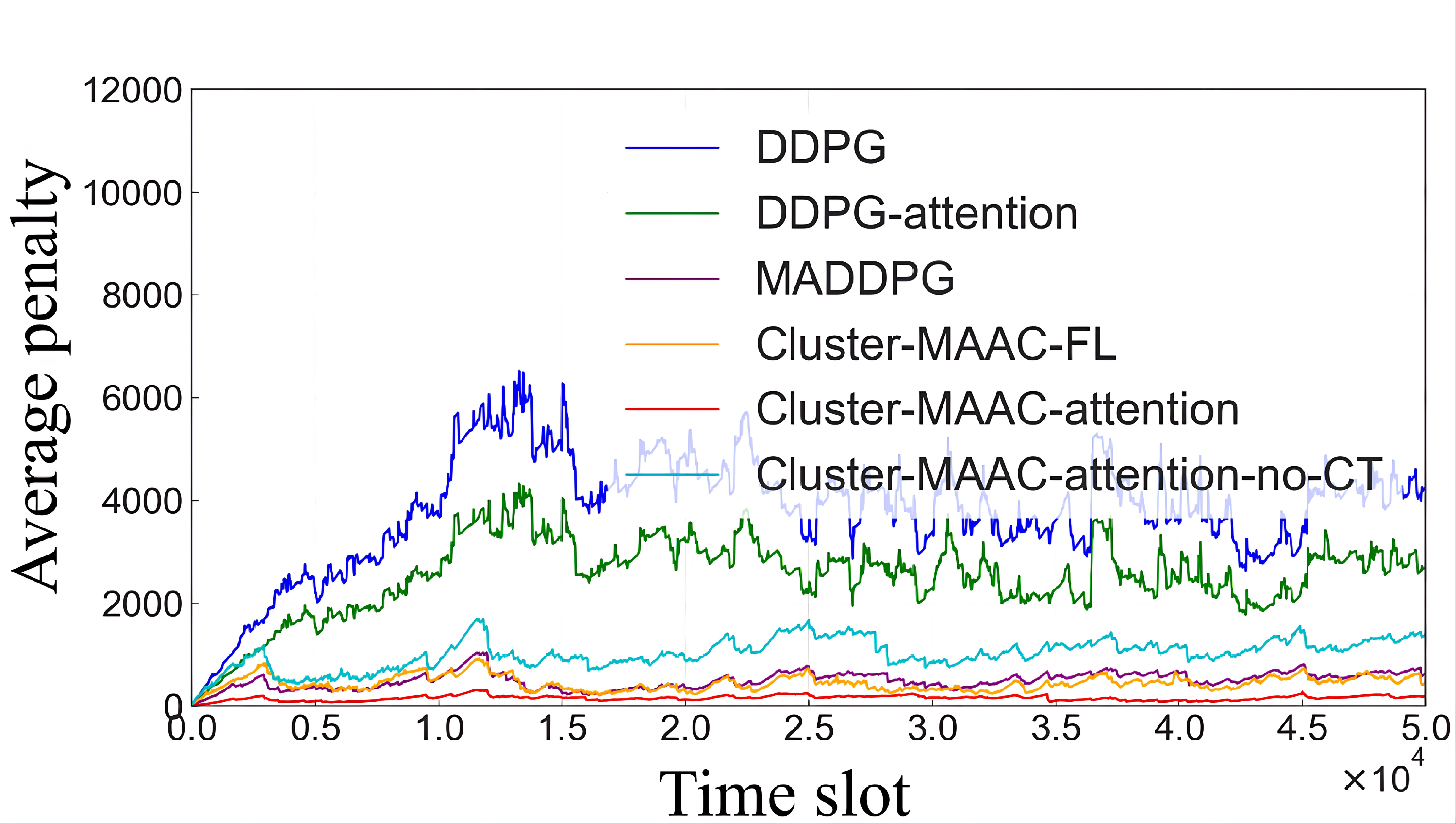}}
  \hfill
  \subcaptionbox{\label{fig:F2-07.03.24}}{%
    \includegraphics[width=.32\linewidth]{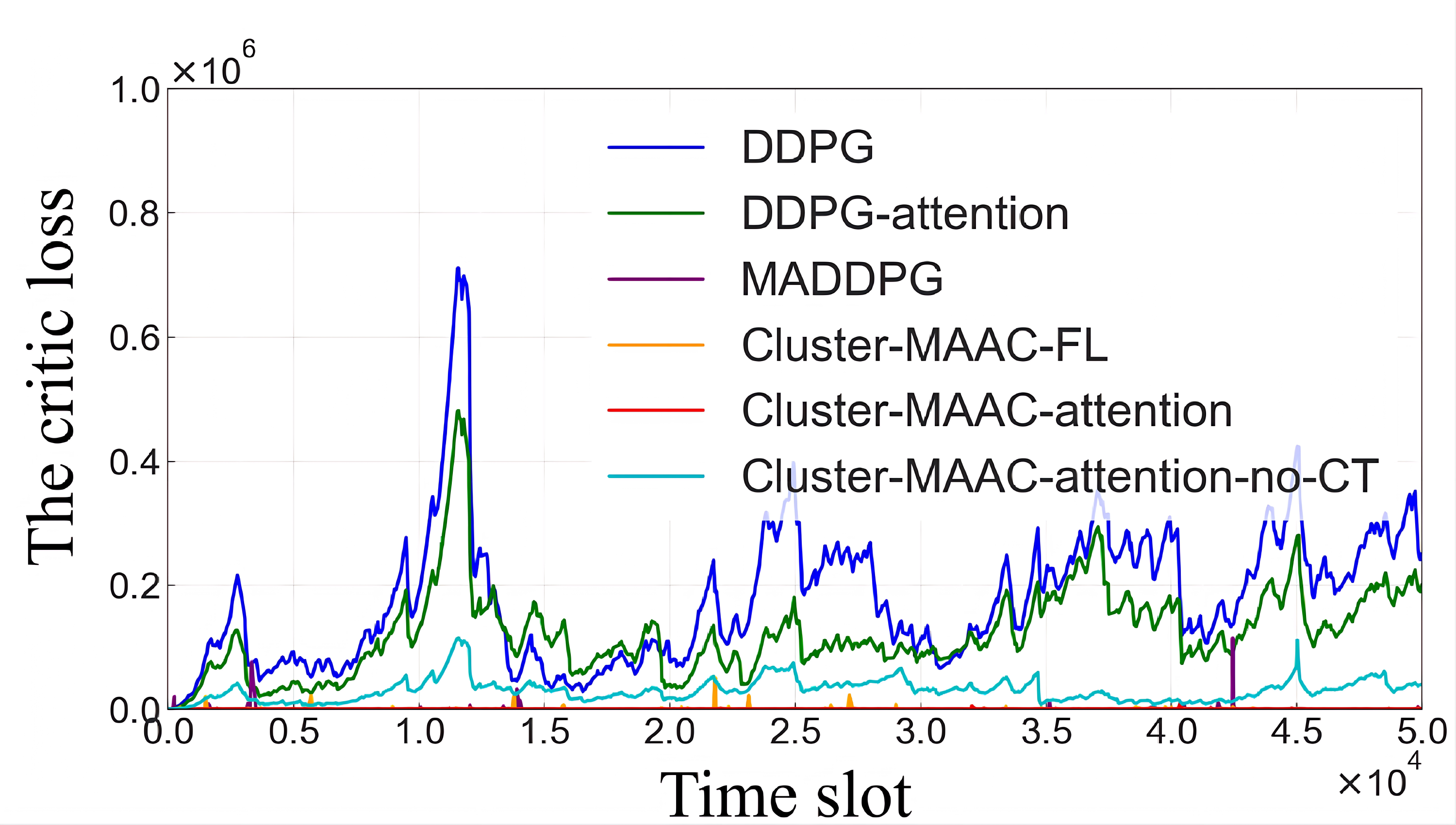}}
  \hfill
  \subcaptionbox{\label{fig:04.06.26-covert-differ-AL}}{%
     \includegraphics[width=.32\linewidth]{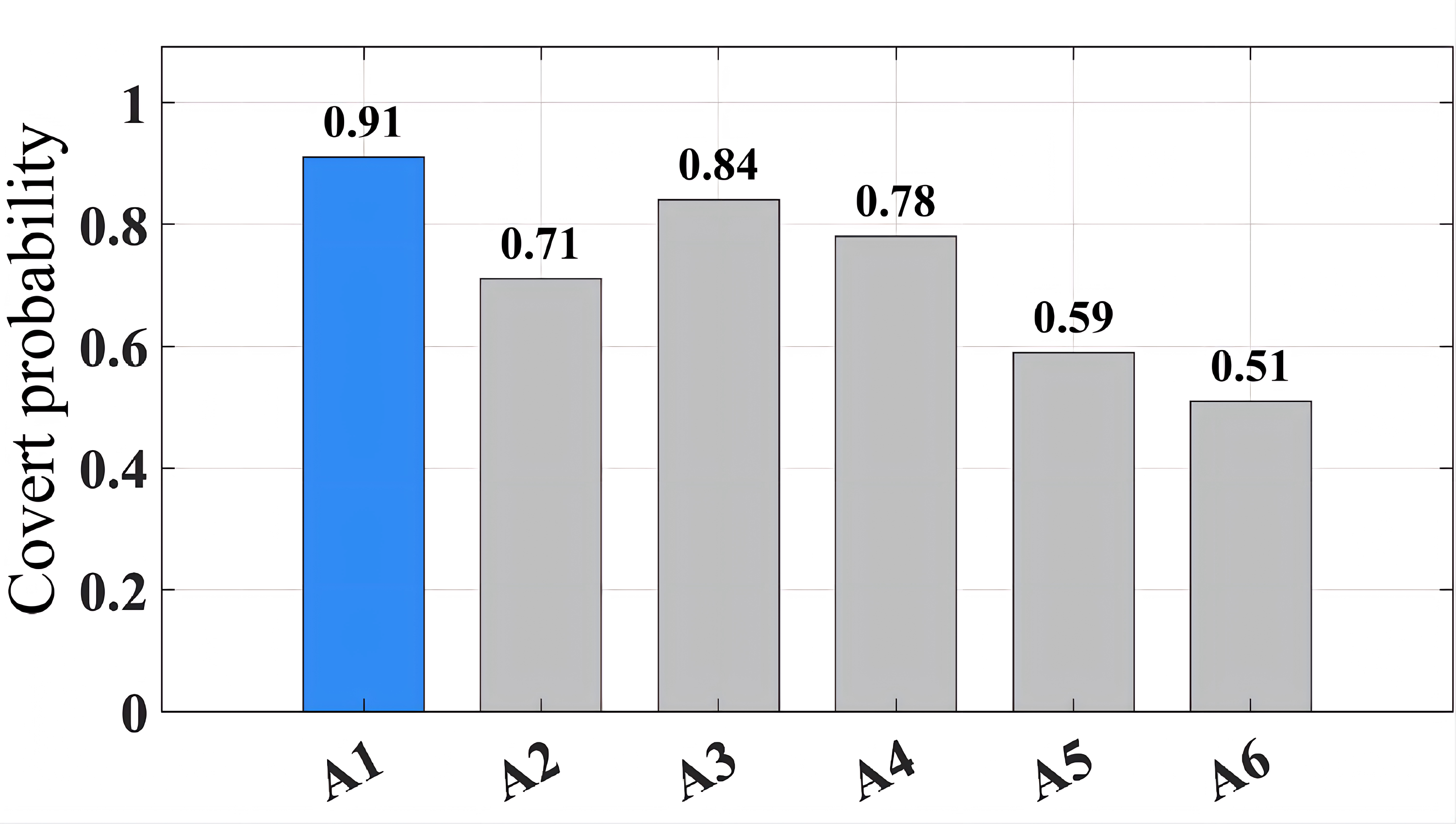}
     }
  \hfill
  \caption{%
\begin{small}
(\subref{fig:F3-07.03.24}) Average penalty vs Time slot;
 (\subref{fig:F2-07.03.24}) Critic loss function for different algorithms;  
\textcolor{black}{(\subref{fig:04.06.26-covert-differ-AL}) Covert probability for different algorithms. 
}
\end{small}}
\label{06.22.25-penalty-Results-fig4}
  \vspace{-0.5em}  %
\end{figure*}

\textcolor{black}{In Fig. \ref{fig:F3-07.03.24}, we evaluate the performance of cross-technology offloading (i.e., backup strategy $\mu=4$) by using our Cluster-MAAC-attention algorithm and incorporating cross-technology collaboration on other implementations as shown in Table \ref{tab:different algorithms}.
}
\textcolor{black}{
Our cluster-MAAC-attention algorithm achieves about one-quarter of the penalty of Cluster-MAAC-attention-no-CT, showing that CT offloading enlarges the set of feasible covert offloading opportunities by allowing Alice to switch to alternative Bobs that are less exposed to nearby Willies.
It also consistently outperforms Cluster-MAAC-FL and MADDPG, with lower and more stable penalty values, indicating the benefit of combining attention with federated learning.
}
In addition, compared to existing algorithms such as DDPG, our Cluster-MAAC-attention algorithm achieves 20 times less penalty, converges significantly faster, and is more stable. 
\textcolor{black}{In fact, DDPG does not converge within $50,000$ training slots.}
We also find that the attention weight mechanism in DDPG-attention and Cluster-MAAC-attention significantly enhanced the agents' ability to focus on key information during training. This translates into better predictions and lower penalties.

\begin{figure*}[t]  %
  \captionsetup{font=small}          %
  \captionsetup[sub]{font=small}     %
  \centering
  \subcaptionbox{\label{fig:12.27.23-map-center-W}}{%
    \includegraphics[width=.24\linewidth]{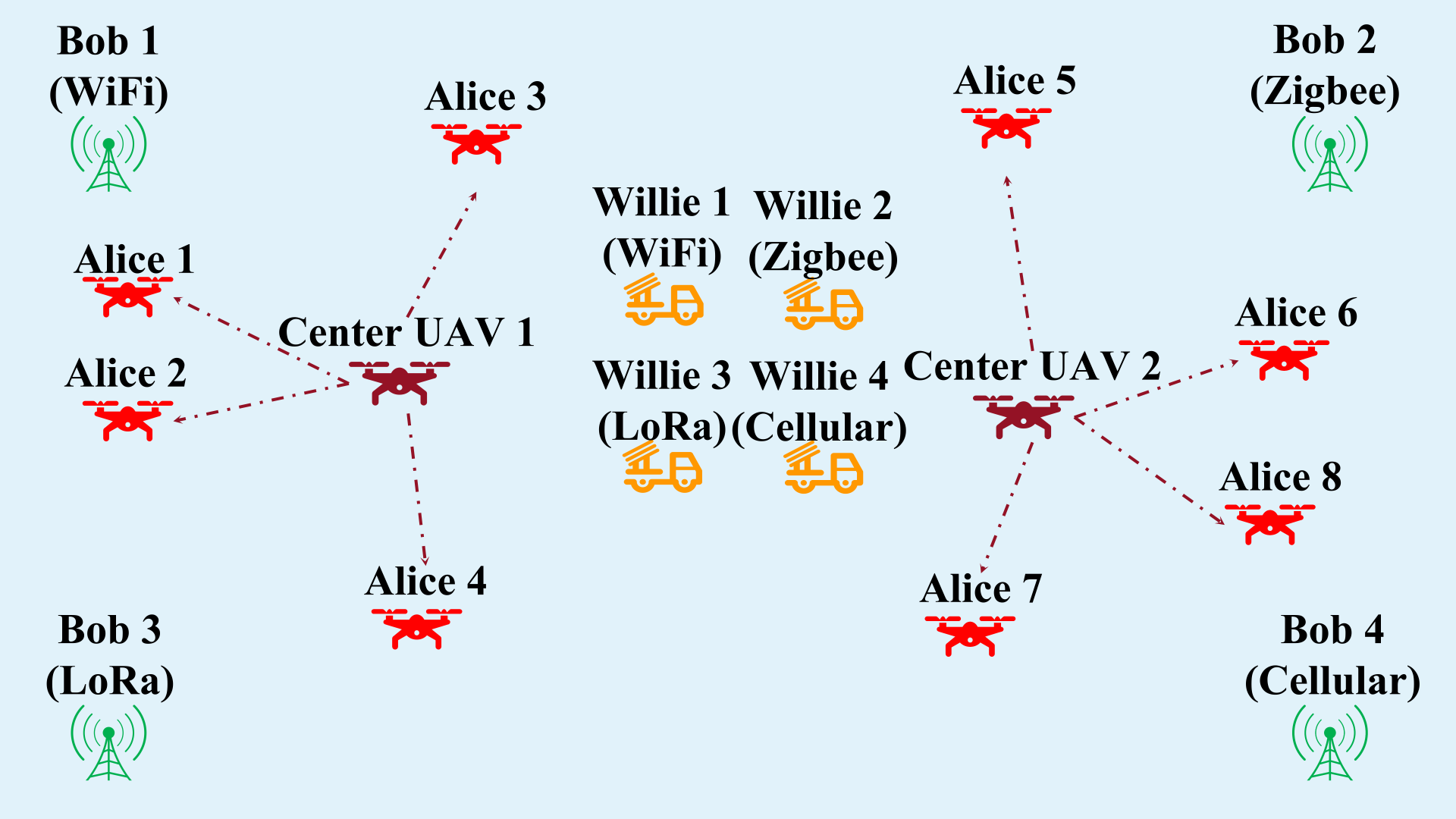}}
  \hfill
  \subcaptionbox{\label{fig:06.14.24-map-2-W-b-same}}{%
    \includegraphics[width=.24\linewidth]{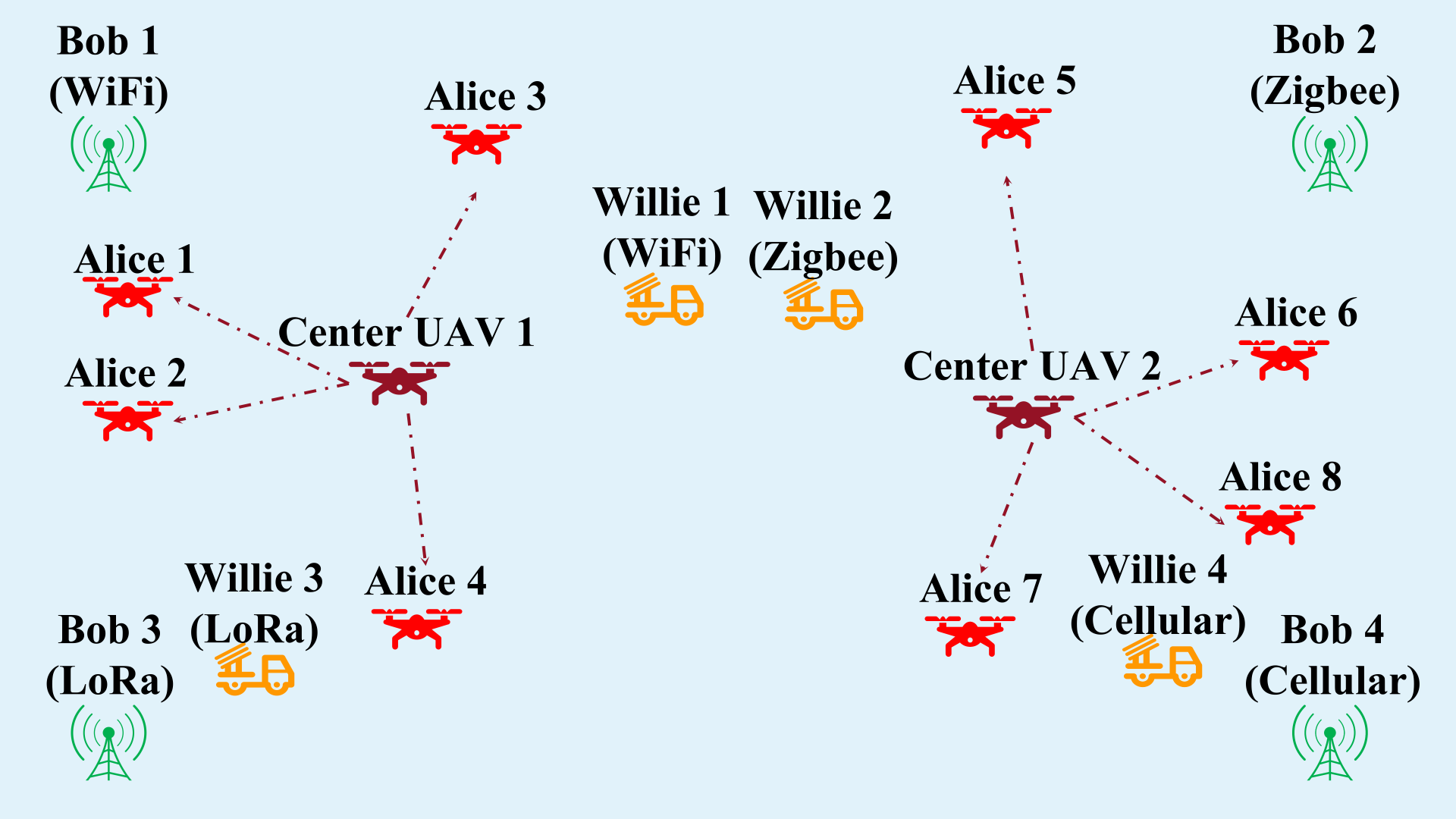}}    
  \hfill
  \subcaptionbox{\label{fig:06.14.24-map-W-between-b}}{%
    \includegraphics[width=.24\linewidth]{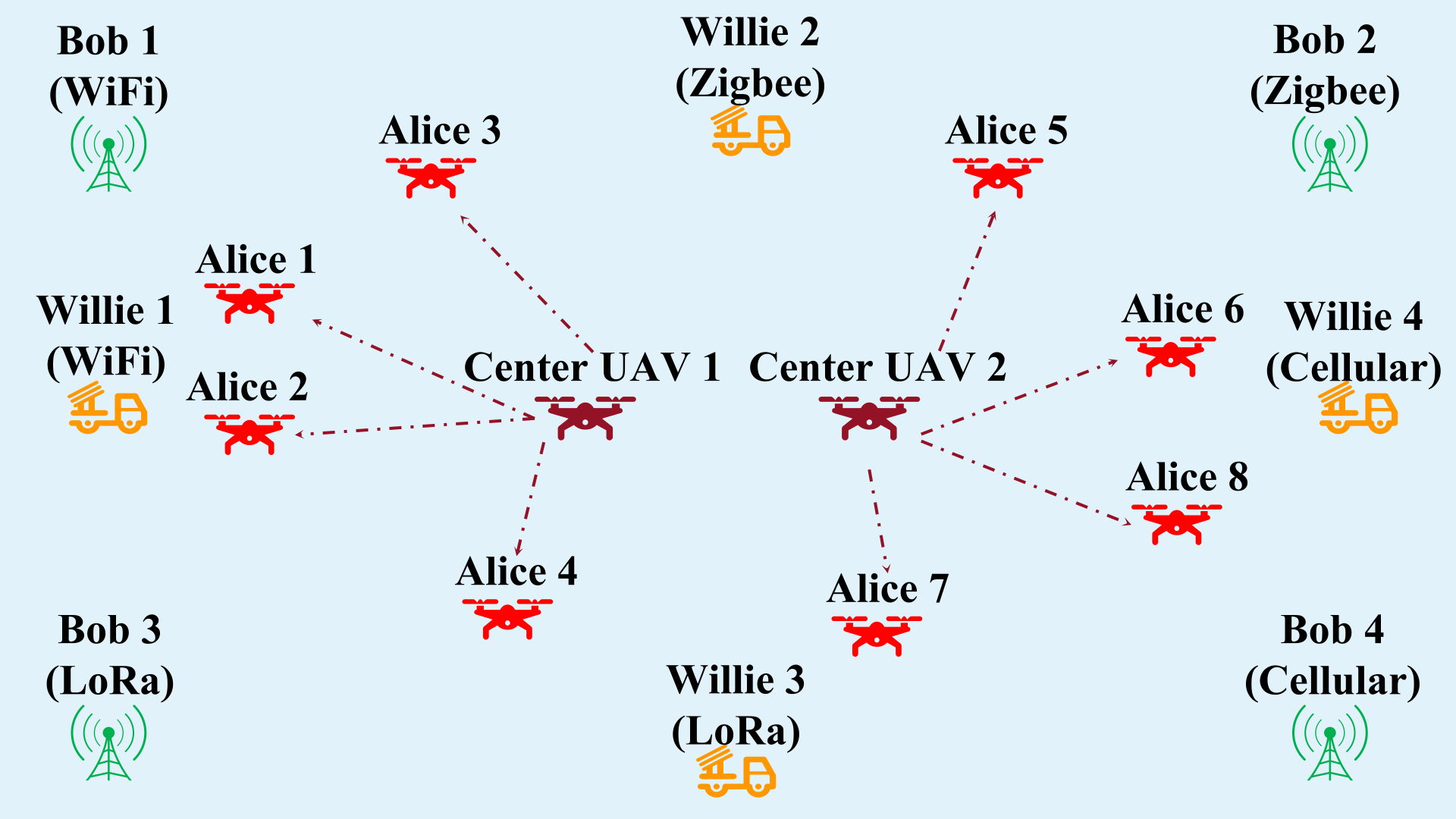}}
  \hfill
  \subcaptionbox{\label{fig:06.14.24-map-4-W-1-b}}{%
    \includegraphics[width=.24\linewidth]{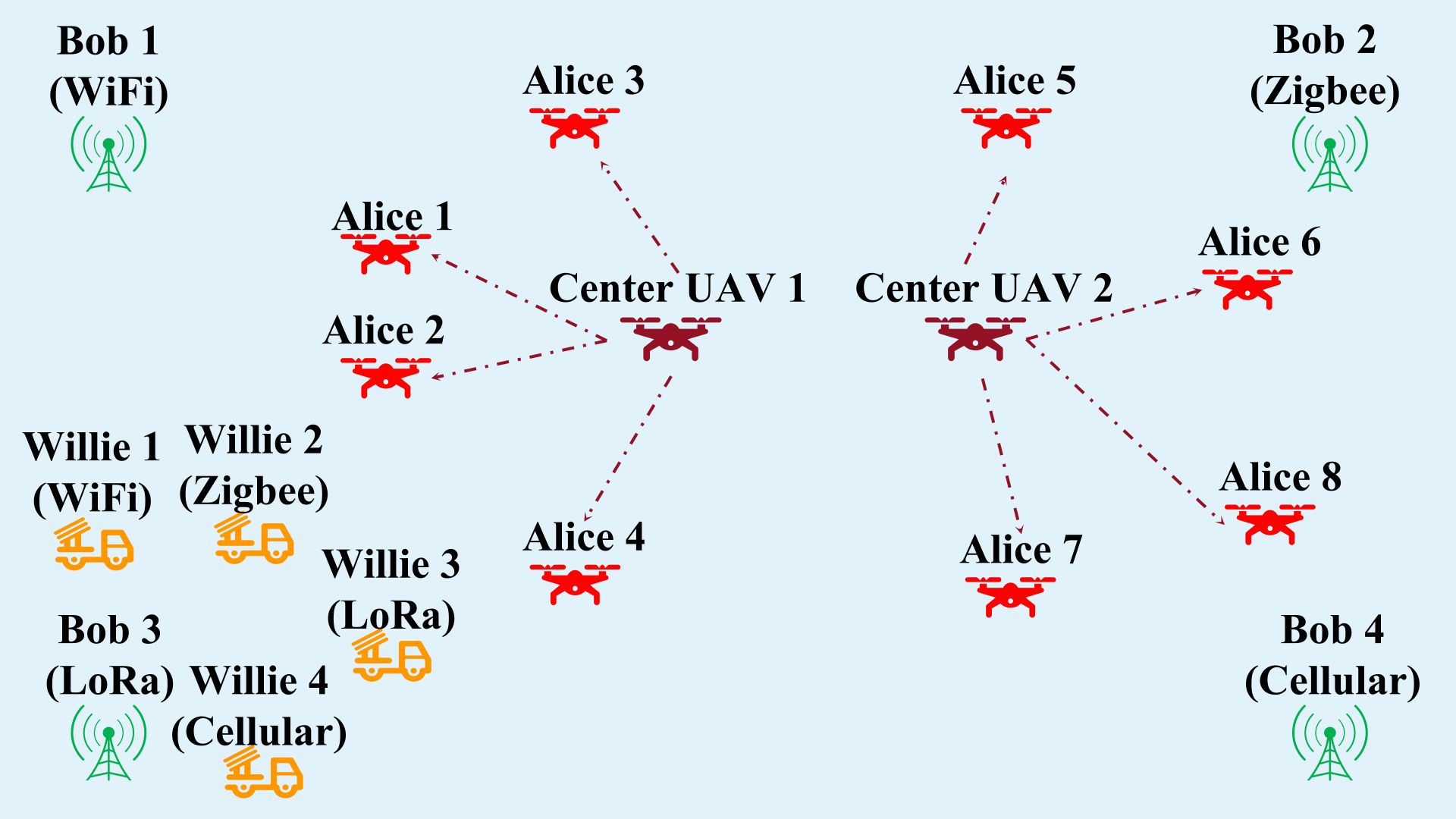}}
  \caption{%
\begin{small}(\subref{fig:12.27.23-map-center-W}) Simulation map 1 (4 Willies in the center of the map);
 (\subref{fig:06.14.24-map-2-W-b-same}) Simulation map 2 (2 Willies in the center, 2 Willies near Bobs); 
 (\subref{fig:06.14.24-map-W-between-b}) Simulation map 3 (Willies between Bobs); 
 (\subref{fig:06.14.24-map-4-W-1-b}) Simulation map 4 (4 Willies near 1 Bob).
\end{small}}
\label{06.22.25-Simulation maps}
  \vspace{-1em}  %
\end{figure*}
\begin{figure*}[t]  %
  \captionsetup{font=small}          %
  \captionsetup[sub]{font=small}     %
  \centering
  \subcaptionbox{\label{fig:12.27.23-F3-penalty-differ-cluster}}{%
    \includegraphics[width=.32\linewidth]{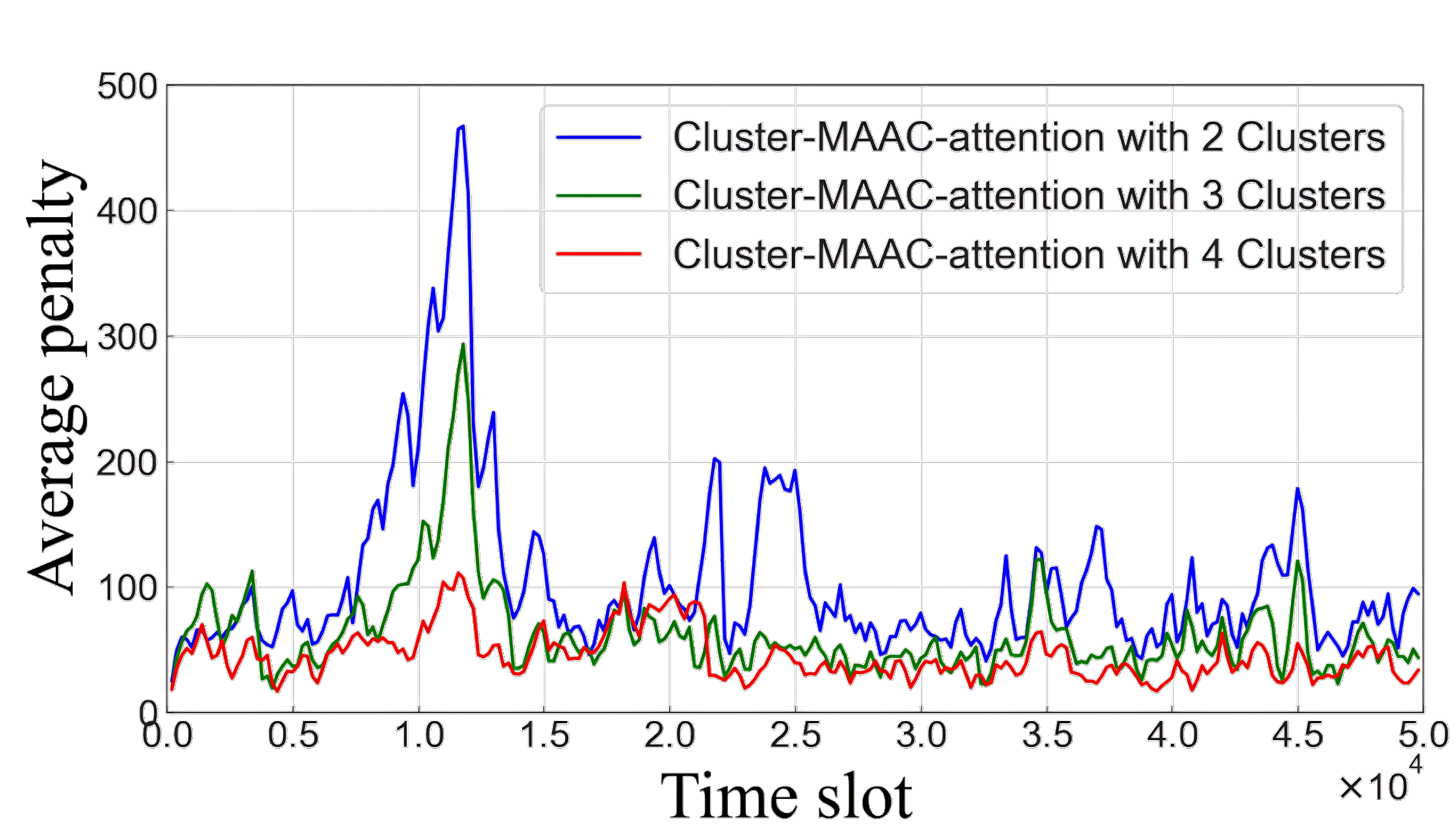}}
  \hfill
  \subcaptionbox{\label{fig: 04.11.24-penalty-compare-token}}{%
    \includegraphics[width=.32\linewidth]{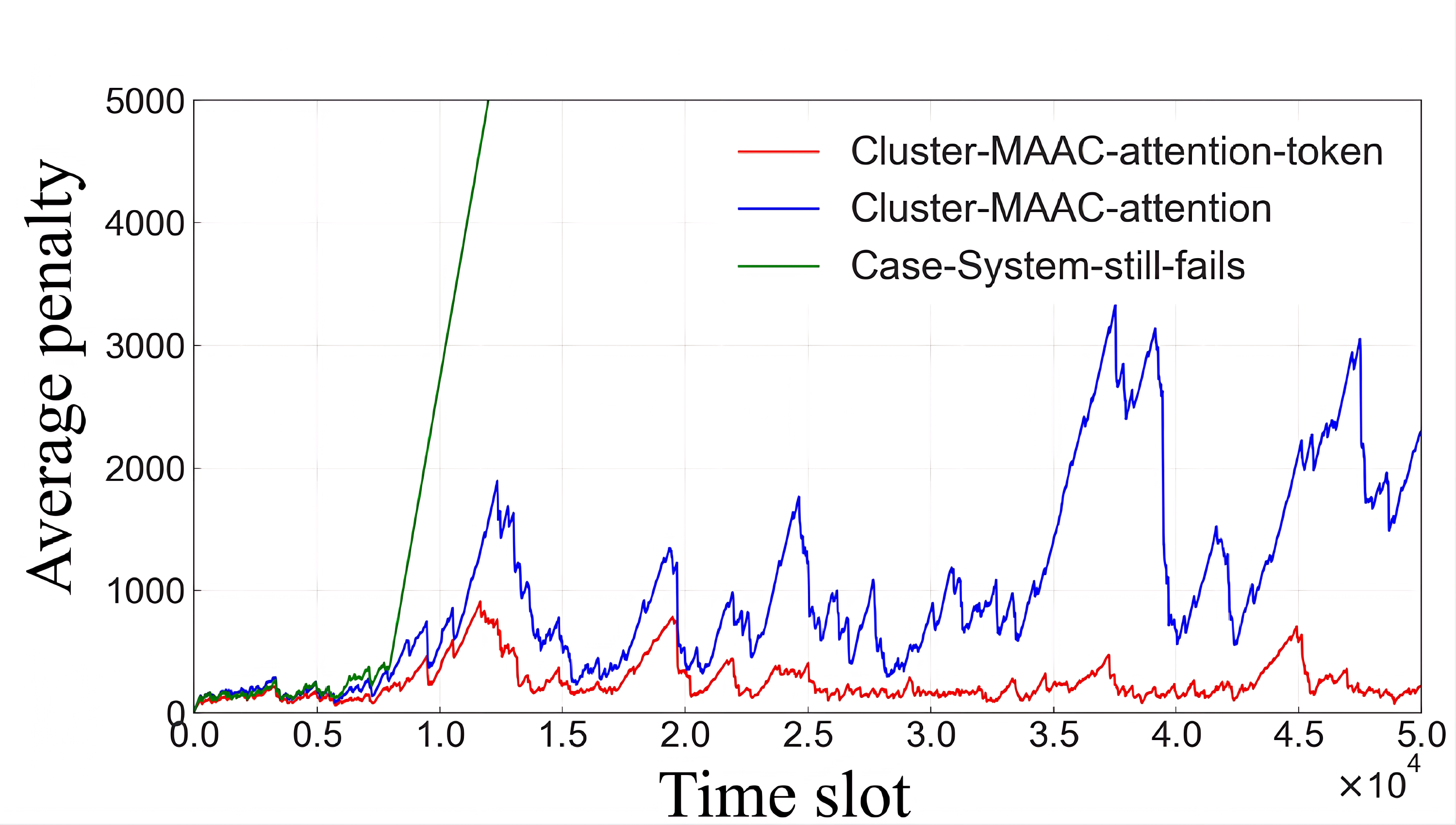}}
  \hfill
  \subcaptionbox{\label{fig: 04.11.24-worst-age-token-num-suav}}{%
    \includegraphics[width=.32\linewidth]{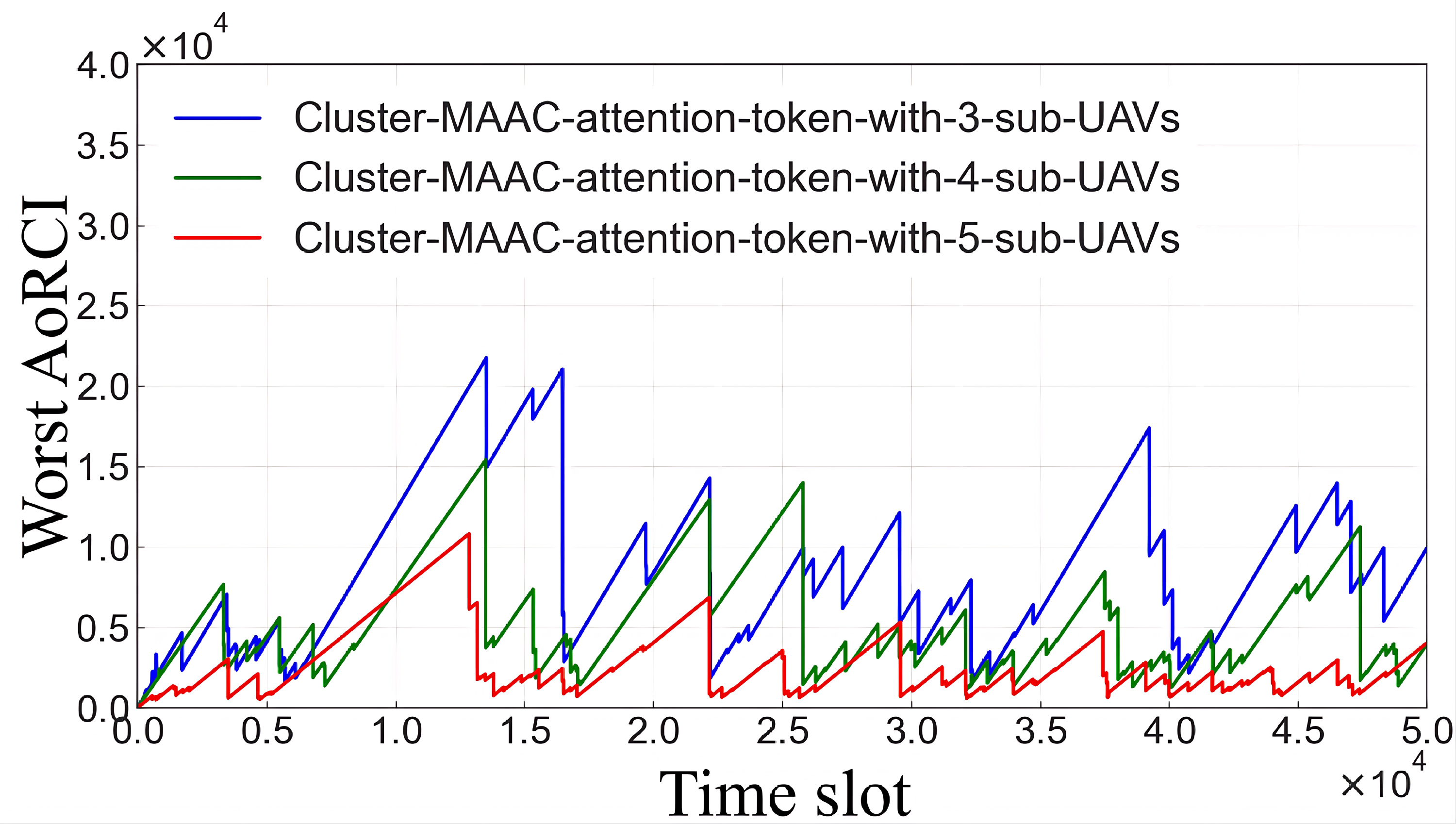}
    }
  \hfill
  \caption{%
\begin{small}
(\subref{fig:12.27.23-F3-penalty-differ-cluster}) Average penalty vs time slot under a different number of clusters with 4 sub-UAVs per cluster;
(\subref{fig: 04.11.24-penalty-compare-token}) Average penalty vs time slot with/without token mechanism;
(\subref{fig: 04.11.24-worst-age-token-num-suav}) Worst AoRCI vs Time slot under different numbers of sub-UAVs per cluster.
\end{small}}
\label{06.22.25-penalty-Results}
  \vspace{-0.5em}  %
\end{figure*}
\begin{figure}[tb!]
    \centering
\includegraphics[width=0.38\textwidth]{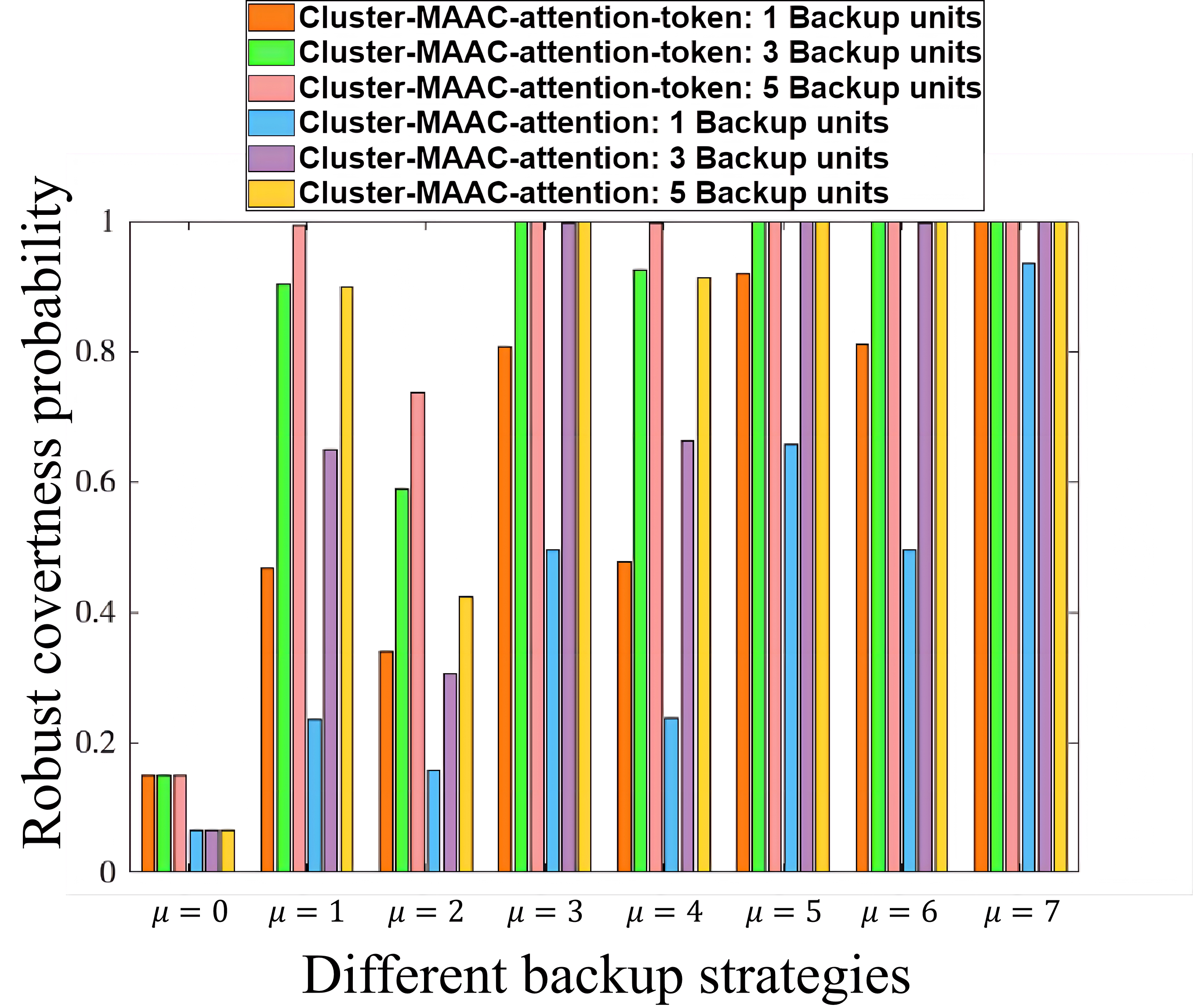}
		\caption{\textcolor{black}{Robust covertness probability for backup strategy $\mu$.}}
  \label{fig: 07.18.24-case-token-old-compare-robustness}
		\vspace{-0.5em}
\end{figure}
\begin{figure}[tb!]
    \centering
\includegraphics[width=0.33\textwidth]{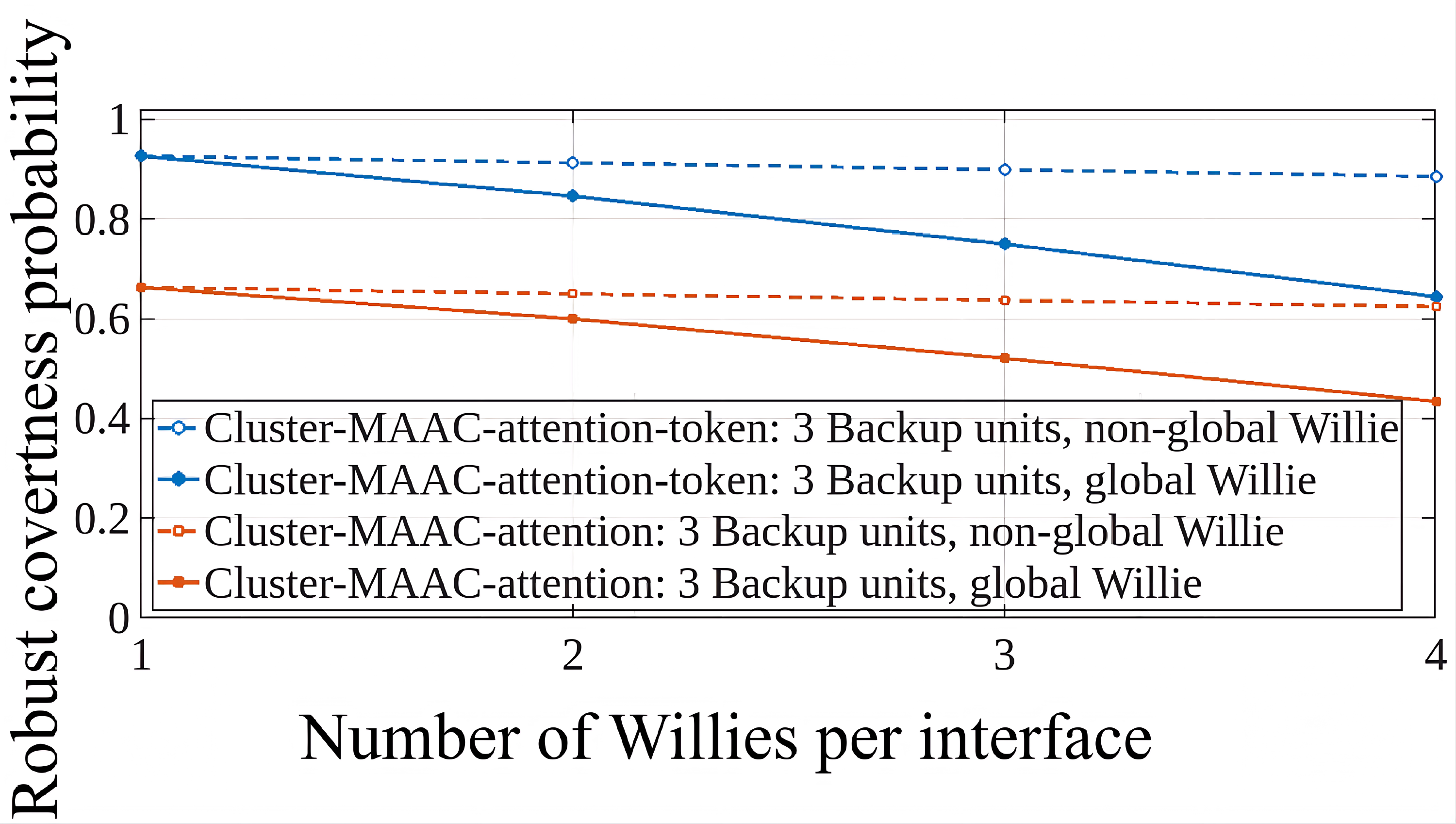}
		\caption{\textcolor{black}{Robust covertness probability under global and non-global Willie ($\mu = 4$).}}
  \label{fig: 03.31.26-global-Willie-compare-token}
		\vspace{-0.5em}
\end{figure}

The critic loss function for each of these schemes is shown in Fig. \ref{fig:F2-07.03.24}. It is obtained as a result of the minimization of the error between the model's predictions and the actual targets. 
The DDPG-attention has a lower loss function and smaller fluctuations than DDPG, showing that the former can make better predictions. Cluster-MAAC-attention has a smaller loss function and is more stable than Cluster-MAAC-FL, which means that the network model can be better trained after the attention mechanism assists in extracting feature values. The Cluster-MAAC-attention algorithm has the lowest loss function throughout the training duration, whereas the DDPG algorithm shows the highest. Although the learning ability of Cluster-MAAC-attention-no-CT is superior to DDPG, it also fails to converge during the training period, indicating that the network model was not able to learn the best strategies. \textcolor{black}{This is because with no-CT, it takes more time for Alice to find a suitable Bob to offload the data.}  

\textcolor{black}{
Table~\ref{tab: 07.09.24-table-single} further confirms the gain of CT collaboration: allowing collection and offloading over different RATs markedly reduces both AoRCI and penalty relative to same-technology offloading.
}
\textcolor{black}{
Comparing the performance when only one protocol is used, LoRa performs best because it has the largest observation range (80m), whereas WiFi performs worst due to its smallest observation range (30m) and therefore the highest penalty.}

\begin{table}[tb!]
\centering
\caption{\textcolor{black}{AoRCI and penalty for cross-technology collaboration and no collaboration for Map 1.}}
\setlength{\tabcolsep}{0.65mm}{
\resizebox{0.5\textwidth}{!}{
\begin{tabular}{|c|cc|cc|}
\hline
\multirow{2}{*}{\textbf{Approach}} & \multicolumn{2}{c|}{\textbf{Average AoRCI}}         & \multicolumn{2}{c|}{\textbf{Average Penalty}}     \\ \cline{2-5} 
                                   & \multicolumn{1}{c|}{\textbf{mean}} & \textbf{std} & \multicolumn{1}{c|}{\textbf{mean}} & \textbf{std} \\ \hline
Cluster-MAAC-attention             & \multicolumn{1}{c|}{304.71}        & 158.72       & \multicolumn{1}{c|}{152.41}        & 79.36        \\ \hline
Cluster-MAAC-attention-WiFi        & \multicolumn{1}{c|}{6950.91}       & 2262.27      & \multicolumn{1}{c|}{3475.55}       & 1131.17      \\ \hline
Cluster-MAAC-attention-Zigbee      & \multicolumn{1}{c|}{6239.65}       & 2005.64      & \multicolumn{1}{c|}{3119.90}       & 1002.83      \\ \hline
Cluster-MAAC-attention-LoRa        & \multicolumn{1}{c|}{3276.08}       & 1051.98      & \multicolumn{1}{c|}{1638.11}       & 525.99       \\ \hline
Cluster-MAAC-attention-Cellular    & \multicolumn{1}{c|}{5731.47}       & 1780.51      & \multicolumn{1}{c|}{2865.81}       & 890.26       \\ \hline
\end{tabular}
}}
\label{tab: 07.09.24-table-single}
\end{table}

\begin{table}[tb!]
\centering
\caption{\textcolor{black}{Covert probability for different offloading radius $r_{off}$ (m) and maximum power $P_{max}$ (W) for Map 1.}}
\resizebox{0.5\textwidth}{!}{
\begin{tabular}{|p{1.2in}|p{.65in}|p{.7in}|p{.5in}|}
\hline
\textbf{Cluster-MAAC-attention}      & $r_{off}$= 100,$ P_{max=0.4}$ & $r_{off}$= 50,$ P_{max=0.4}$ & $r_{off}$=50, $P_{max=0.2}$ \\ \hline

Covert offloaded packets  & 238703          &243088                    & 227469                             \\ \hline
Total transmitted packets & 311078           &305044                   & 249406                             \\ \hline
Covert probability        & 0.77           &0.80                   & 0.91                             \\ \hline
\end{tabular}}
\label{tab: 12.27.23-compare-differ-off-r}
\end{table}
\begin{table}[tb!]
\centering
\caption{\textcolor{black}{Covert probability for our proposed scheme with $r_{off}$ = 50 m and $P_{max}$ = 0.2 using different covert thresholds and Map 1.}} 
\textcolor{black}{\begin{tabular}{|p{1.12in}|p{0.25in}|p{0.25in}|p{0.25in}|p{0.27in}|p{0.27in}|}
\hline
$P_{th,x_0}$                     & 0.1    & 0.2    & 0.3    & 0.4    & 0.5    \\ \hline
Covert offloaded packets  & 85990  & 100912 & 105552 & 108155 & 109443 \\ \hline
Total transmitted packets & 114802 & 114811 & 114816 & 114832 & 114841 \\ \hline
Covert probability        & 0.75   & 0.88   & 0.92   & 0.94   & 0.95   \\ \hline
\end{tabular}}
\label{tab: 05.15.25-different-threshold}
\end{table}
\begin{table}[h!]
\centering
\caption{\textcolor{black}{Comparison of different deployment scenarios with $r_{off}$ = 50 m and $P_{max}$ = 0.2 W}}
\begin{tabular}{|p{1in}|p{0.4in}|p{0.4in}|p{0.4in}|p{0.4in}|}
\hline \textbf{Cluster-MAAC-attention}     
 & \textbf{Map 1 \textcolor{black}{(Fig. \ref{fig:12.27.23-map-center-W})}} & \textbf{Map 2 \textcolor{black}{(Fig. \ref{fig:06.14.24-map-2-W-b-same})}} & \textbf{Map 3 \textcolor{black}{(Fig. \ref{fig:06.14.24-map-W-between-b})}} & \textbf{Map 4 \textcolor{black}{(Fig. \ref{fig:06.14.24-map-4-W-1-b})}} \\
\hline
\textbf{Covert offloaded packets} & 229703 & 219575 & 207098 & 238009 \\
\hline
\textbf{Total transmitted packets} & 252556 & 252367 & 252174 & 252664 \\
\hline
\textbf{Covert probability} & 0.91 & 0.87 & 0.82 & 0.94 \\
\hline
\end{tabular}
\label{tab: 06.14.24-deployment_map}
\end{table}

\subsection{Covert Communication Analysis}

We assess the probability of achieving covertness in our system, defined as the ratio of data packets that Alice offloads to Bob without being detected to the total transmitted data packets by Alice.
\textcolor{black}{
Fig.~\ref{fig:04.06.26-covert-differ-AL} shows that the proposed Cluster-MAAC-attention (A1)
attains the highest covert probability among all considered schemes.
This improvement suggests the benefit of combining attention-based coordination with cross-technology collaboration for enhancing transmission covertness.
}
We consider different scenarios with different placements of Willies as illustrated in Fig. \ref{fig:12.27.23-map-center-W} to \ref{fig:06.14.24-map-4-W-1-b}. In Table \ref{tab: 12.27.23-compare-differ-off-r}, we evaluate the probability of covertness using map 1 in Fig. \ref{fig:12.27.23-map-center-W} for
different offloading radius and transmission power.
When we decrease the maximum offloading radius for Alice from 100 to 50m, and the maximum transmission power from 0.4 to 0.2, the probability of covert communication increases from 0.77 to 0.91. This is because, with shorter transmission ranges and less power, it is more challenging for Willies to detect the transmissions. As a result, the number of packets transmitted is reduced approximately by 4\%. 

\textcolor{black}{We compare the performance in terms of number of packets offloaded and the covert probability under different power thresholds $P_{th,x_0}$ at Willie $x_0$ in Table \ref{tab: 05.15.25-different-threshold}. We set the maximum epoch time to 20000 and select map 1. We can see that as the power threshold $P_{th,x_0}$ increases, the covert probability also increases. }
\textcolor{black}{Tight constraints $(P_{th,x_0}=0.1)$ compel the UAV to adopt conservative transmit powers, yielding a covert probability of~0.75.  As the threshold is relaxed to~0.3, the covert probability increases to~0.92. Beyond $P_{th,x_0}=0.3$ the increment of the gain diminishes.}

\textcolor{black}{In Table \ref{tab: 06.14.24-deployment_map}, we also compare the impact of different deployment scenarios with different locations of Willies and we assumed that Alice's offloading radius is 50m and maximum power is 0.2W. As shown in map 4 in Fig. \ref{fig:06.14.24-map-4-W-1-b}, we can find that when Willies are deployed near one Bob, the probability of covert communication is the largest 0.94. This is because 3 out of 4 Willies are far away from their corresponding Bob. As shown in map 3 in Fig. \ref{fig:06.14.24-map-W-between-b}, when each Willie is deployed between Bobs, there is a lower probability of achieving covertness because the distance between Willie and the corresponding Bob is the shortest. We also compared the case where four Willies are deployed at the center of the map in map 1, and the case where two Willies are deployed at the center of the map and the other two are near the corresponding Bob in map 2. %
In these scenarios, the covert probability drops to 0.82 and 0.87, respectively. %
}

\textcolor{black}{In the previous simulations, our network had 2 clusters. In the sequel, we assess the performance with different number of clusters and more overall UAVs.
As shown in Fig. \ref{fig:12.27.23-F3-penalty-differ-cluster}, we explore the impact of different numbers of clusters on the system for the same number of IoT devices and UAVs per cluster. 
Increasing the number of clusters results in a lower and more stable penalty since multi-cluster cooperation through FL improves the coordination, communication, and learning capabilities of the system. By a more frequent information exchange of model parameters, the network model builds a more accurate observation of the environment, which improves training. 
Moreover, as the number of clusters increases, more UAVs collect and offload the data which reduces the AoRCI and the penalty.}
\begin{figure*}[t]  %
  \captionsetup{font=small}          %
  \captionsetup[sub]{font=small}     %
  \centering
  \subcaptionbox{\label{fig: 12.23.25-differ-P_EAV-token}}{%
    \includegraphics[width=.32\linewidth]{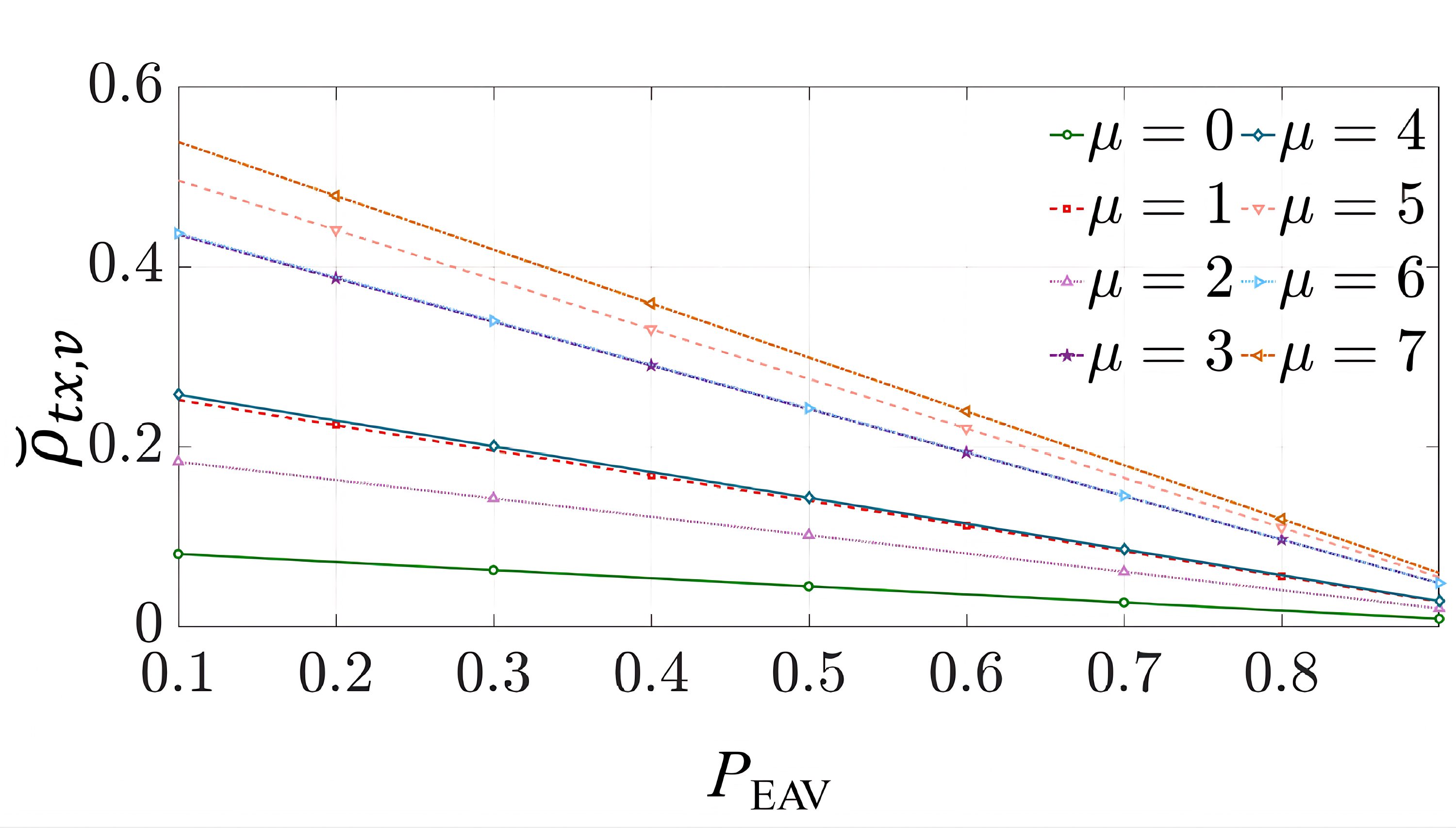}}
  \hfill
  \subcaptionbox{\label{fig: 01.22.26-PCTL}}{%
    \includegraphics[width=.32\linewidth]{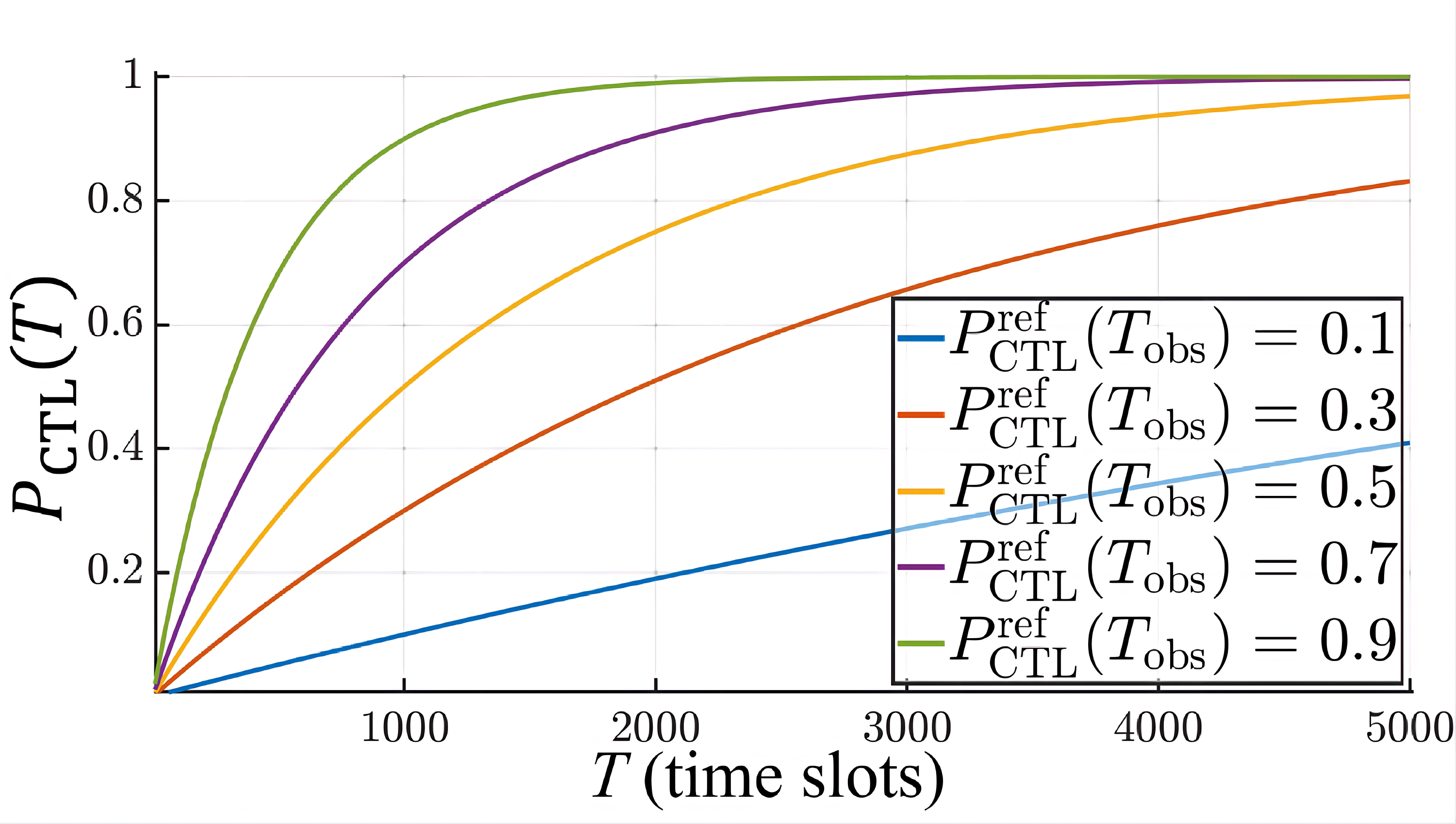}}
  \hfill
  \subcaptionbox{\label{fig: 01.22.26-temple-robust-token}}{%
    \includegraphics[width=.32\linewidth]{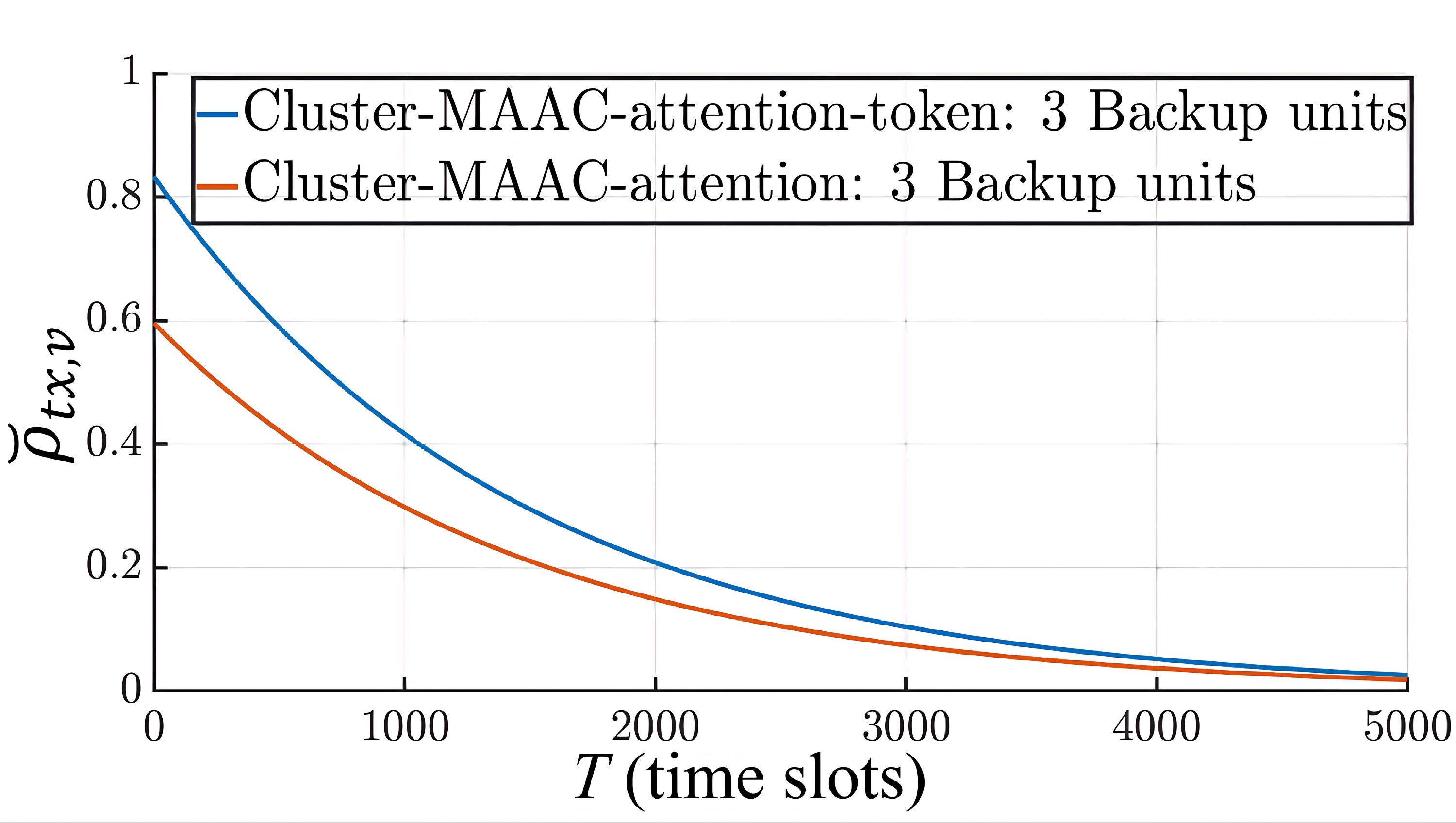}
    }
  \hfill
  \caption{%
\begin{small}
(\subref{fig: 12.23.25-differ-P_EAV-token}) The impact of different $P_{EAV}$ on $\breve{\rho}_{tx,v}$ under a token-based mechanism;
(\subref{fig: 01.22.26-PCTL}) \textcolor{black}{$P_{\mathrm{CTL}}(T)$ versus $T$;}
(\subref{fig: 01.22.26-temple-robust-token}) \textcolor{black}{$\breve{\rho}_{tx,v}(T)$ under token-based and no-token mechanisms.}
\end{small}}
\label{04.09.26-Fig-9a-10a-10b}
  \vspace{-0.5em}  %
\end{figure*}
\subsection{\textcolor{black}{Network Reconfiguration and Resilience}}
 \textcolor{black}{
 We evaluate the performance of our algorithm under center-UAV and/or sub-UAV failures, and measure its resilience, i.e., its ability to recover from such failures. 
 To cope with center-UAV failures, we incorporate the token mechanism described in Section~V.E, under which the backup controller is selected according to the recovery score and then provides the power-allocation policy for the reconfigured cluster.
 }
 \textcolor{black}{
 Unless otherwise stated, we set $delay_{center}=10$ slots, and $delay_{update}=8$ slots, so that $delay_{reconf}=18$ slots for the case with the token mechanism. 
 }
 Our proposed scheme is named Cluster-MAAC-attention-token.
\textcolor{black}{In %
Fig. \ref{fig: 04.11.24-penalty-compare-token}, we show the average penalty after a center UAV failure at time slot 8000.} 
 We compared it with two cases without center UAV reconfiguration: one that uses the last power policy before failure occurs (Cluster-MAAC-attention) and another one without any power policy (Case-System-still-fails). 
\textcolor{black}{
We found that Cluster-MAAC-attention-token quickly converges and maintains a stable penalty after system reconfiguration through the token mechanism and after retraining, which means our system can successfully rebuild the cluster structure and implement a new power strategy assignment for the new center UAV. In contrast, \textcolor{black}{Cluster-MAAC-attention}, due to the failure of the center UAV and the inability to update the power strategy, the system cannot adjust its strategy in real-time to ensure stability as the environment changes. This leads to constantly fluctuating penalty values. Meanwhile, Case-System-still-fails, due to the system's inability to recover after a failure at the time slot 8000, shows a continuous increase in penalty values.}
\textcolor{black}{Next, in Fig. \ref{fig: 04.11.24-worst-age-token-num-suav} we compare the impact of the number of sub-UAVs on the worst AoRCI after reconfiguration when each cluster has 3, 4, and 5 sub-UAVs before the failure occurs at the 8000 time slot.}
\textcolor{black}{
The worst AoRCI decreases as the number of sub-UAVs increases, indicating that additional sub-UAVs improve load redistribution and coordination after controller failure. In particular, Cluster-MAAC-attention-token-with-5-sub-UAVs achieves the lowest worst AoRCI.}

\subsection{\textcolor{black}{Covert Robustness Probability}}

\textcolor{black}{In Fig. \ref{fig: 07.18.24-case-token-old-compare-robustness},
we present the probability of achieving robust covertness for different backup strategies when there are covert control links available. We can see that when the network is reconfigured with the token mechanism we can achieve robustness close to 1 with backup channels from the same or different protocol. However, using a fixed power policy after the center-UAV fails, such as in Cluster-MAAC-attention, we need more backup connections to achieve that level of robustness. }

\textcolor{black}{
For cross-technology backup strategies ($\mu\in\{4,5,6,7\}$), an interface failure on protocol $\hat{z}$ removes all candidate links on that protocol, which is modeled by setting $l^{\vartheta z}_{ij}(t)=0$ for all channels $\vartheta$ and receivers $j$. 
Consequently, the set of backup protocols is reduced, decreasing the chance that Alice (and the control plane) finds at least one available covert link in \eqref{eq:backup_channels}--\eqref{eq:backup_bobs}, and thus decreasing the robust covertness probability in \eqref{eq:rho_v}.
In the extreme case where only one protocol remains operational (or all backup protocols fail), the strategies with $\mu\ge 4$ degenerate to the single-technology backup cases, $\mu=5 \rightarrow \mu=1$ (backup channels only), 
$\mu=6 \rightarrow \mu=2$ (backup Bobs only), and 
$\mu=7 \rightarrow \mu=3$ (backup channels + backup Bobs). This is consistent with the link-availability trends in Fig.~\ref{fig: 07.18.24-case-token-old-compare-robustness}. Consequently, the robust covertness probability drops from $91.94\%$, $81\%$, and $99.86\%$ to $46.71\%$, $33.98\%$, and $80.73\%$, respectively.
}

\textcolor{black}{
We also analyze the effect of increasing $M_z$, the number of Willies monitoring RAT $z$. The non-global case models independent local monitoring, while the global Willie case follows the cooperative detection model in (\ref{eq:fusion_detection}); hence, the two coincide at $M_z=1$. As shown in Fig.~\ref{fig: 03.31.26-global-Willie-compare-token}, token-based reconfiguration preserves higher robust covertness than the no-token scheme, and the gap between global and non-global Willie increases with $M_z$, indicating that as Willie fuses more observations from other Willies, the detection probability per RAT increases.
}

\subsection{\textcolor{black}{Impact of $P_{\mathrm{EAV}}$ and Control Signal Inference}}
We next examine the impact of data eavesdropping and control signal inference on the temporal robust covert transmission probability, $\breve{\rho}{tx,v}(T)$, defined in \eqref{eq:rho_breve}. As shown in Fig.~\ref{fig: 12.23.25-differ-P_EAV-token}, we consider Cluster-MAAC-attention-token with a single backup unit and evaluate different backup strategies under varying values of $P{\mathrm{EAV}}$. The results show that $\breve{\rho}{tx,v}(T)$ decreases monotonically as $P{\mathrm{EAV}}$ increases. Moreover, the separation among the curves indicates that, even under the same single-backup-unit setting, the choice of backup strategy has a noticeable impact on temporal robustness.
\textcolor{black}{
Fig.~\ref{fig: 01.22.26-PCTL} then illustrates the accumulation effect of control-plane inference. Based on \eqref{eq:pctl}, we obtain $\lambda_{\mathrm{CTL}}$ at the reference window $T_{\mathrm{obs}}=1000$ by specifying $P_{\mathrm{CTL}}(T_{\mathrm{obs}})\in\{0.1,0.3,0.5,0.7,0.9\}$ and computing the corresponding $\lambda_{\mathrm{CTL}}$ from \eqref{eq:lambda_ctl}. Larger $P_{\mathrm{CTL}}(T_{\mathrm{obs}})$ implies larger $\lambda_{\mathrm{CTL}}$ and drives $P_{\mathrm{CTL}}(T)$ to approach one faster as $T$ increases.
}
\textcolor{black}{
Building on this result, Fig.~\ref{fig: 01.22.26-temple-robust-token} compares $\breve{\rho}_{tx,v}(T)$ under $P_{\mathrm{EAV}}=0.1$ and $P_{\mathrm{CTL}}(T_{\mathrm{obs}})=0.5$ for three backup units with and without the token mechanism. 
Under the same backup strategy $\mu=4$, the token mechanism yields higher $\breve{\rho}_{tx,v}(T)$ because it enables post-failure swarm reconfiguration and improves the covert control signal robustness and, in turn, better preserves robust covert data connectivity. 
Nevertheless, both curves decay with $T$ due to the factor $(1-P_{\mathrm{CTL}}(T))$ in \eqref{eq:rho_breve}, indicating that prolonged passive observation progressively decreases temporal robustness.
}

\section{\textcolor{black}{Conclusion}}

This paper studied robust covert communication in UAV-swarm-assisted heterogeneous IoT networks, jointly accounting for both covert data transmission and covert control signaling. We developed a collaborative framework that jointly optimizes data scheduling, power allocation, cross-technology offloading, backup selection, and controller reconfiguration to minimize a new metric, the AoRCI, and communication cost under a strong adversarial model. 
To solve the problem, we proposed cluster-MAAC-attention, a cluster-based multi-agent actor--critic framework with federated learning and attention-based coordination. We also designed backup strategies and a token-based reconfiguration mechanism to preserve covert connectivity under failures. Simulation results showed that the proposed scheme significantly outperforms benchmark methods in penalty, AoRCI, covert offloading performance, robustness, and convergence.

Future work will explore inference-aware relay collaboration and diversified backup mapping and reconfiguration policies, as well as extend the framework to additional wireless protocols and spectrum bands.

\bibliographystyle{IEEEtran}

\bibliography{bibliography}

\end{document}